\PassOptionsToPackage{hyphens}{url}
\documentclass[conference]{IEEEtran}
\IEEEoverridecommandlockouts
\usepackage{cite}
\usepackage{amsmath,amssymb,amsfonts}
\usepackage{mathtools}
\usepackage{bm}
\usepackage{amsthm}
\usepackage{algorithmic}
\usepackage{tabularx}
\usepackage{booktabs}
\usepackage{balance}
\usepackage{graphicx}
\usepackage{textcomp}
\usepackage{makecell}
\usepackage{xcolor}
\usepackage{enumerate}
\definecolor{micro}{RGB}{0,0,0}
\usepackage{tablefootnote}
\usepackage[inline]{enumitem}
\setlist[itemize]{leftmargin=*,itemindent=0pt,labelsep=0.5em}
\usepackage{enumerate}
\usepackage{pifont}
\newcommand{\cmark}{\textcolor{green!60!black}{\ding{52}}}
\newcommand{\xmark}{\textcolor{red}{\ding{55}}}

\usepackage{caption} 
\usepackage[hidelinks]{hyperref}
\newtheorem{lemma}{Lemma}
\theoremstyle{plain} 
\newtheorem{theorem}{Theorem}
\theoremstyle{remark} 

\newtheorem{definition}{Definition}

\def\BibTeX{{\rm B\kern-.05em{\sc i\kern-.025em b}\kern-.08em
    T\kern-.1667em\lower.7ex\hbox{E}\kern-.125emX}}
\begin{document}

\title{Ariadne: An Efficient Deadlock-Free Temporal RDA with Local Tags and Interleaved Switching
\thanks{Xiangyu Kong and Yi Huang contributed equally to this work.}
\thanks{Corresponding authors: Jianfeng Zhu (jfzhu@tsinghua.edu.cn) and Leibo Liu (liulb@tsinghua.edu.cn).}
}

\author{%
\IEEEauthorblockA{%
\begin{tabularx}{\textwidth}{@{}>{\centering\arraybackslash}X>{\centering\arraybackslash}X>{\centering\arraybackslash}X@{}}
\shortstack[c]{1\textsuperscript{st} Xiangyu Kong\textsuperscript{1,*}\\ kxy21@mails.tsinghua.edu.com} &
\shortstack[c]{2\textsuperscript{nd} Yi Huang\textsuperscript{1,*}\\ y-huang21@mails.tsinghua.edu.com} &
\shortstack[c]{3\textsuperscript{rd} Jianfeng Zhu\textsuperscript{1,\textdagger}\\ jfzhu@tsinghua.edu.cn} \\[1.2ex]
\shortstack[c]{4\textsuperscript{th} Liangwei Li\textsuperscript{1}\\ lilw@mail.tsinghua.edu.cn} &
\shortstack[c]{5\textsuperscript{th} Jinyi Chen\textsuperscript{1}\\ chenjy21@mails.tsinghua.edu.cn} &
\shortstack[c]{6\textsuperscript{th} Xiao Li\textsuperscript{1}\\ lixiao6@tsinghua.edu.cn} \\[1.2ex]
\shortstack[c]{7\textsuperscript{th} Mingyu Gao\textsuperscript{2}\\ gaomy@tsinghua.edu.cn} &
\shortstack[c]{8\textsuperscript{th} Guiqiang Peng\textsuperscript{3}\\ pengguiqiang@ecosda.com} &
\shortstack[c]{9\textsuperscript{th} Shaojun Wei\textsuperscript{1}\\ wsj@tsinghua.edu.cn} \\[1.2ex]
\multicolumn{3}{c}{
\shortstack[c]{10\textsuperscript{th} Aoyang Zhang\textsuperscript{1}\\ aoyang@tsinghua.edu.cn}
\hspace{7em}
\shortstack[c]{11\textsuperscript{th} Leibo Liu\textsuperscript{1,\textdagger}\\ liulb@tsinghua.edu.cn}}
\end{tabularx}\\[0.8ex]
\textsuperscript{1}\textit{School of Integrated Circuits, BNRist, Tsinghua University}, Beijing, China\\
\textsuperscript{2}\textit{Institute for Interdisciplinary Information Sciences, Tsinghua University}, Beijing, China\\
\textsuperscript{3}\textit{Shanghai Eastern Computing Technology Co., Ltd.}, Shanghai, China
}
}

\maketitle

\begin{abstract}

  Reconfigurable dataflow architectures (RDAs) provide an attractive substrate for compute- and control-intensive tasks by tightly coupling computation with communication and triggering execution by data availability. Spatial RDAs deliver high throughput, but suffer from significant overhead in the absence of resource sharing; they frequently require configuration swaps and experience utilization collapse when program sizes grow large. Temporal RDAs ease placement pressure via time-multiplexed execution, yet many rely on compiler-enforced safety and remain vulnerable to deadlock hazards—bounded FIFOs that starve low-priority instructions and shared input channels that accumulate partial matches. These safety gaps ultimately cap efficiency and limit attainable performance.

We present a safe and highly efficient temporal RDA that guarantees deadlock-free forward progress for resource sharing, while incorporating scalable tag management and non-blocking instruction switching to attain high efficiency. The core runtime protocol combines priority demotion on backpressure with tag-aware ingress admission, eliminating cyclic waits and half-match stalls. A receiver-local tag namespace bounds the tag space independent of program size, enabling precise matching, multicast, and composable scaling across tiles. A safe pipelining and non-blocking switching scheme for multi-cycle operations allows instructions to yield their issue slots while pending and resume upon completion, exposing fine-grained concurrency and effectively hiding long latencies.
Collectively, these mechanisms establish a practical and highly efficient RDA architecture.

Evaluated across diverse workloads with highly dynamic trigger behavior, our system sustains high utilization and delivers up to \textbf{1.76$\times$} execution time speed-up and \textbf{1.62$\times$} perf/W over state-of-the-art RDAs, with no observed deadlocks.
\end{abstract}


\section{Introduction}

High-performance computing (HPC) and edge computing are increasingly dominated by dynamic and irregular workloads, including molecular dynamics, weather and climate modeling, graph analytics (e.g., BFS/SSSP), real-time robotics perception, and event-driven sensor fusion. In these applications, parallelism is triggered by data arrival, predicate outcomes, and asynchronous dependency resolution rather than regular static loop structure. Meanwhile, both domains are constrained by stringent energy budgets---system-level power/cooling limits in HPC and thermal/battery limits at the edge. This trend exposes the limits of conventional architectures: CPUs are constrained by limited ILP and control overhead, GPUs suffer from divergence and synchronization costs under irregular control flow, and NPUs are effective on static tensor-style pipelines but require substantial host coordination for dynamic control.

Reconfigurable dataflow architectures (RDAs) \cite{liu2019survey} offer a compelling opportunity. By tightly coupling computation and communication and firing instructions on data availability, RDAs naturally expose fine-grained data-dependent parallelism with lower control and data-movement overhead. Compared with conventional processors, they can open larger parallel windows with simpler control and fewer energy budget.

\subsection{Spatial vs. Temporal RDAs}
Existing RDAs can be broadly classified into two paradigms: \textit{spatial} and \textit{temporal}. Spatial RDAs \cite{agarwal2024tyr,kong2025raccoon,feng2023amber,prabhakar2025sambanova,gobieski2022riptide,serafin2023pipestitch,nowatzki2017stream,prabhakar2017plasticine,3dra} map the full dataflow graph (DFG) onto a fixed compute array. They provide high throughput when kernels fit on-chip, but as program size grows, mapping pressure forces configuration time-slicing, causing swap stalls, state backup/restore overhead, and utilization collapse on branch-heavy trigger-driven code.

Temporal RDAs \cite{nikhil2002executing,papadopoulos1990monsoon,swanson2003wavescalar,swanson2007wavescalar,sankaralingam2003trips,sankaralingam2004trips,parashar2013triggered,juneja2025nexus} time-multiplex PE resources and thus offer stronger resource-efficiency potential under large or dynamic workloads. However, this same resource sharing introduces the core tension of temporal execution: scalable high-efficiency reuse versus provable forward progress under bounded hardware resources. Under realistic dynamic readiness and backpressure, temporal RDAs are vulnerable to two canonical deadlock hazards in cyclic DFGs:

\begin{itemize}
\item \textbf{Bounded-FIFO starvation of low-priority instructions:} aggressive issuing of high-priority recurrences can fill FIFOs, preventing draining tokens and starving low-priority instructions.
\item \textbf{Shared-channel half-match accumulation:} fast-path tokens can monopolize shared ingress queues, blocking slow-path operands and accumulating unmatched partial states.
\end{itemize}

\begin{figure}
    \centering
    \includegraphics[trim=0 0 -3 0,width=1\linewidth]{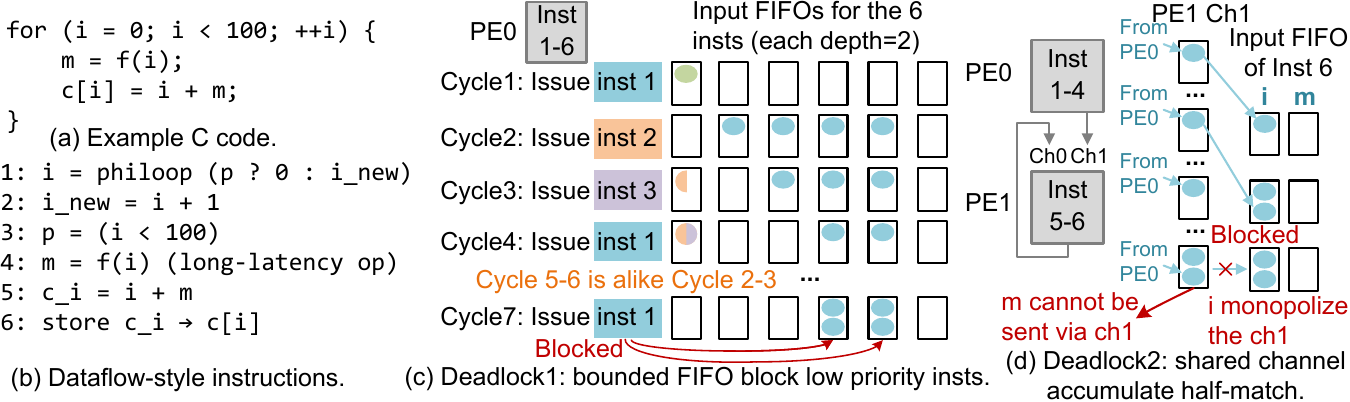}
    \caption{A motivational example of two potential deadlocks.}
    \label{fig:mot}
\end{figure}

\subsection{Motivational Example of Deadlock}\label{sec:mot}
Our motivational example (Fig.~\ref{fig:mot}) anchors this risk. 
Each instruction has a \textit{fixed default priority} indicated by its id. 
Inst 1 is a $philoop/carry$ node, directly outputs its inital value (0) in cycle 1.
In cycles 1–3, insts 1–3 issue sequentially, inst 1 produces $i$ which feeds insts 2/3/4/5. In cycle 4, inst 1 reissues as all inputs are ready; by the third recurrence, the bounded FIFOs on 1→{4,5} are full, preventing further enqueues. Because 4/5 are lower priority, they are never scheduled to drain their inputs. Shown in Fig. \ref{fig:mot}(c), the high-priority recurrence thus blocks forward progress (since we are considering a fully-dynamic system, the firing is controlled by the priority and inputs rather than the program order).

To illustrate another scenario, suppose two PEs exist: PE$_0$ executes insts 1–4 and PE$_1$ executes 5–7. Tokens produced by the same PE share an input channel. The production rate of $i$-tokens exceeds that of $m$-tokens, PE$_1$’s input channel becomes saturated with $i$s, preventing $m$s from matching. As shown in Fig. \ref{fig:mot}(d), this causes partial-match accumulation, eventually stalling all PEs.

Crucially, this is not accidental. It is a structural risk induced by temporal multiplexing under bounded-resource constraints (bounded FIFOs, shared channels, and concurrent matching). This observation defines the first objective of this work: \textit{guarantee deadlock-free forward progress under realistic resource bounds}.

\subsection{Limits of Existing Approaches}
Prior temporal RDAs have addressed deadlock risks through hardw-are-heavy designs and software-aware constraints, but each path introduces significant side effects. TTDA and WaveScalar/WaveCache rely on large buffering/matching storage and restrict loop issuing to absorb overflow pressure, which raises area/energy cost and constrains performance \cite{nikhil2002executing,swanson2003wavescalar,swanson2007wavescalar}. TIA, CDSDC, and Nexus shift much of deadlock avoidance to compiler analysis and mapping constraints, leading to long compilation time and often degraded mapping quality/performance under dynamic interactions \cite{parashar2013triggered,zhu2025cdsdc,EDWAC,juneja2025nexus}. TRIPS uses strict in-order block execution to avoid cyclic hazards, but this ordering discipline can reduce exploitable parallelism \cite{sankaralingam2003trips,sankaralingam2004trips}. Static SDF offers a deadlock-free paradigm, yet it primarily applies to static dataflow settings with static scheduling and limited control dynamism \cite{sdf}.

Beyond deadlock handling, temporal RDAs also face two efficien-cy-critical bottlenecks. First, safe multi-cycle instruction interleaving is difficult under shared bounded resources: naive interleaving can introduce new wait dependencies or force conservative scheduling that sacrifices utilization. Second, tag namespace growth with program size and dynamic instance context inflates token metadata, matching structures, and storage pressure, directly limiting scalability and energy efficiency.

As a result, existing systems struggle to simultaneously achieve low overhead, scalability, high performance, and provable safety.

\subsection{Deadlock-First Design, then Efficiency}
Our design follows a two-layer principle: \textit{safety first, efficiency second}. At the safety layer, we formalize resource-sensitive deadlock conditions in temporal RDAs and introduce a lightweight runtime protocol that guarantees deadlock-free progress under bounded resources. Specifically, \textit{priority demotion on backpressure} prevents recurrence-driven starvation, while \textit{tag-aware ingress admission} prevents shared-channel half-match buildup.

On top of this verified foundation, we introduce two efficiency mechanisms. First, \textit{non-blocking multi-cycle pipelining/interleaving} allows long-latency instructions to yield issue slots while pending and resume on completion, exposing concurrency and hiding latency. Second, a \textit{receiver-local tag namespace} decouples tag complexity from global program scale, reducing matching/storage pressure while preserving precise matching, multicast support, and multi-tile composability.

The key point is that efficiency does not compete with safety: both are co-designed, with performance optimizations built on provable forward progress.

{\color{micro}In short, prior temporal RDAs trade deadlock safety for efficiency: compiler constraints limit parallelism, while heavy buffering/tagging adds cost. Ariadne breaks this tradeoff with lightweight runtime deadlock avoidance, local tags, and non-blocking switching for high utilization.}

\begin{table*}[t]
  \centering
  \caption{Representative RDAs: tag scaling, deadlock handling, non-blocking design intra-PE, and limitations.}
  \label{tab:rda-compare}
  \setlength{\tabcolsep}{3pt}
  \renewcommand{\arraystretch}{1.05}
  \resizebox{\linewidth}{!}{
  \begin{tabular}{
    p{2cm}  
    p{2cm}  
    p{4.2cm}  
    p{4.2cm}  
    p{4.5cm}  
  }
    \toprule
    System & Tag namespace & Deadlock handling & Non-blocking design intra-PE & Limitations \\
    \midrule
    TTDA~\cite{nikhil2002executing} &
    O(instructions) &
    \xmark\ Large associative matching stores; k-loop bounding; token spill to memory &
    \xmark\ Large memory can buffer all the results of multi-cycle ALUs &
    Matching state grows with dynamic concurrency; high area/power overhead from large associative structures \\


    \parbox[t]{2cm}{WaveScalar\cite{swanson2003wavescalar}\\/WaveCache \cite{swanson2007wavescalar}} &
    \parbox[t]{2cm}{O(instructions $\times$ wave instance)} &
    \xmark\ Wave-commit ordering; token spill to memory; bubble/virtual channel NoC\cite{dally1987deadlock}*; k-loop bounding \cite{culler1990managing} &
    \xmark\ Large memory can buffer all the results of multi-cycle ALUs &
    Requires strict commit order; frequent calls/irregular control shrink waves and reduce exploitable ILP \\

    \parbox[t]{2cm}{EDGE \cite{burger2004edge}\\/TRIPS\cite{sankaralingam2003trips}} &
    O(instructions $\times$ block instance) &
    \parbox[t]{4.2cm}{\xmark\ Block-commit ordering;\\  dimension order routing*; guaranteed buffer location for every packet*} &
    \xmark\ Strict in-order acyclic block execution relieves the deadlock hazard of sharing multi-cycle ALUs &
    Requires strict commit order; frequent calls/irregular control shrink hyperblocks and reduce exploitable ILP \\

    \parbox[t]{2cm}{TIA \cite{parashar2013triggered} \\/CDSDC \cite{zhu2025cdsdc}} &
    O(instructions) &
    \xmark\ Triggered with buffer-state predicates; compile-time analysis prevents cyclic buffer dependencies &
    \xmark\ Multi-cycle instructions occupy the issuing PE until completion &
    Sensitive to buffer sizing and routing assumptions; dynamic interactions remain unsafe \\

    Nexus \cite{juneja2025nexus} &
    O(instructions $\times$ PEs) &
    \xmark\  Bubble NoC protocol \cite{carlstedt2023bubble}*; west-first turn model \cite{glass1992turn}*; innermost acyclic loop body &
    \xmark\ Pipelining and switching multi-cycle instructions is laid to the compiler to avoid deadlock &
    High message-passing overhead; only for innermost affine loops; host intervention cost \\

    This Work &
    Constant per PE &
    \cmark\  Priority demotion on backpressure; tag-aware ingress admission &
    \cmark\ Non-blocking instruction-switching to interleave independent instructions to hide latency &
    Additional runtime control logic \\
    \bottomrule
  \end{tabular}
  }
\begin{flushleft}
\textbf{Legend:} \cmark = Low overhead, \xmark = High overhead.

\vspace{1pt}
* NoC-level design, such as bubble/virtual channel, can only prevent network blocking, but cannot fundamentally solve the problems of PE-level deadlock.
\end{flushleft}
\label{tab:rda2}
\end{table*}

\subsection{Contributions and Outcomes}
In summary, this work contributes 
\begin{itemize}
    \item A provably deadlock-free runtime protocol that addresses two key
deadlock hazards in temporal dynamic RDAs.  The protocol is validated through
formal theorems (Section~\ref{sec:proof}) and a synthesizable Verilog
implementation.  The open-source artifact, including the simulator and FPGA
implementation, is available at
\href{https://github.com/SoftwareDefinedChipTHU/Ariadne-artifact}
{the Ariadne artifact repository} and is permanently archived at
\href{https://doi.org/10.5281/zenodo.21544216}
{Zenodo}.
    \item A scalable receiver-local tag namespace that enables composable scale-up/out at constant per-PE cost.
    \item A non-blocking instruction-switching policy for multi-cycle ops that interleaves independent work to hide latency, improving PE utilization without violating deadlock freedom.
\end{itemize}
Together, these compose a temporal RDA that sustains high performance under dynamic triggers, scales efficiently across fabrics, and delivers competitive performance and energy efficiency versus state-of-the-art RDAs—achieving up to \textbf{1.76$\times$} execution-time speedup and \textbf{1.62$\times$} perf/W with zero observed deadlocks.

\section{Background}
\subsection{Taxonomy of Prior RDAs}

A typical RDA integrates a host controller, a PE array, and on-chip context/data memories.
Existing designs can be classified along two orthogonal axes:  multiplexity domain (spatial vs.\ temporal) and scheduling domain (static vs.\ dynamic).

\subsubsection{Multiplexity domain: spatial vs. temporal}
Spatial mapping binds each static DFG node to a dedicated PE, minimizing instruction fetch and context-switch overhead. This design is common in dataflow overlays, where instructions fire when operands become ready \cite{gobieski2022riptide,serafin2023pipestitch,prabhakar2017plasticine}.
Temporal mapping instead time-multiplexes multiple static operations on each PE through instruction/context memories and token routing, improving functional density and amortizing hardware cost. Static temporal designs \cite{mei2003adres,karunaratne2017hycube} typically use compile-time modulo scheduling, while dynamic temporal designs \cite{parashar2013triggered,nikhil2002executing,swanson2003wavescalar,sankaralingam2003trips,juneja2025nexus} select ready operations at runtime via tag matching.
{\color{black}
In this taxonomy, we classify an architecture as \emph{spatial} when each PE is bound to one static instruction node, and \emph{temporal} when a PE multiplexes different static nodes over time.

This axis is central to our deadlock and efficiency study because resource sharing is introduced by temporal multiplexing; therefore, multiplexity domain directly exposes where deadlocks arise and how to design efficient deadlock-free RDAs.
}

\subsubsection{Scheduling domain: static vs. dynamic}
Scheduling domain is orthogonal to multiplexity domain.
Static scheduling fixes issue order, timing, and routing at compile time, yielding predictable execution and lightweight control but weaker adaptability to runtime variation \cite{karunaratne_hycube_2017,mei2003adres,yang2025fexmo}. Dynamic scheduling issues operations on operand arrival and regulates flow with FIFOs/backpressure, improving robustness to irregularity \cite{nowatzki2017stream,gobieski2022riptide,weng_dsagen_2020,parashar2013triggered,nikhil2002executing,juneja2025nexus,voitsechov_control_nodate}.
Some dynamic designs further extend this space: TYR and TTDA enable cross-loop out-of-order execution through ISA-level mechanisms \cite{agarwal2024tyr,nikhil2002executing}, and Nexus adds opportunistic memory-side execution to mitigate load/store imbalance \cite{juneja2025nexus}. These directions are \textit{complementary} to Ariadne: our contribution targets hardware-level deadlock freedom under resource sharing and normal dynamic scheduling and can compose with these extended scheduling/ISA techniques.

\subsection{Toward a Safe and Efficient RDA}
\label{sec:bg-deadlock-tags-compiler}
Deadlock has long been a central concern in multicore systems, yet few temporal dataflow accelerators address it in an efficiency-aware manner.
At the same time, most temporal dataflow designs primarily optimize raw performance, giving less attention to execution policies that improve both performance and energy efficiency.
This gap is increasingly critical because efficiency is now a first-order constraint in both HPC systems (power-limited scaling) and edge systems (tight energy budgets).

Table~\ref{tab:rda-compare} compares representative temporal RDAs.
For clarity, we use \emph{tag} to denote instruction identity and instruction-level control information. Some prior designs \cite{nikhil2002executing} also include a second tag region for context (e.g., loop-iteration) identifiers to enable cross-loop out-of-order execution. Because this ISA-level mechanism is orthogonal to Ariadne and can be integrated independently, our analysis in this paper focuses on the first tag component.

\subsubsection{Deadlock hazards and engineering remedies}
In dataflow models with unbounded queues, deadlock does not occur, because progress depends on data availability rather than resource release~\cite{gilles1974semantics,nikhil2002executing}. In practical systems, however, bounded matching stores, FIFOs, and on-chip networks reintrodue deadlock hazards.
Prior RDAs address these hazards through a range of hardware or compiler techniques.
TTDA~\cite{nikhil2002executing} uses large associative matching stores, \textit{k}-loop bounding to cap in-flight loop instances, and token spilling.
WaveScalar/WaveCache~\cite{swanson2003wavescalar,swanson2007wavescalar} enforces partial wave ordering for memory correctness, and with virtual-channel NoC support~\cite{dally1987deadlock} and \textit{k}-loop bounding~\cite{culler1990managing}.
TRIPS/EDGE~\cite{sankaralingam2003trips,sankaralingam2004trips} similarly relies on block-ordered commit and NoC-level congestion-avoidance mechanisms.
TIA~\cite{parashar2013triggered} and CDSDC~\cite{zhu2025cdsdc} emphasize compile-time safeguards, including rate matching, partial serialization of conflicting paths within a basic block, and static buffer-depth estimation \cite{EDWAC}.
Nexus~\cite{juneja2025nexus} combines Bubble NoC flow control~\cite{carlstedt2023bubble} with turn-model routing constraints~\cite{glass1992turn} to prevent network-level cycles, but still delegates much of deadlock prevention to the compiler.

Concretely, prior designs trade safety for either hardware cost or compiler rigidity. TTDA~\cite{nikhil2002executing} and WaveScalar/WaveCache~\cite{swanson2003wavescalar,swanson2007wavescalar} rely on large hardware structures, while TRIPS/EDGE~\cite{sankaralingam2003trips,sankaralingam2004trips} enforces strict in-order commit that constrains performance. TIA~\cite{parashar2013triggered}, CDSDC~\cite{zhu2025cdsdc}, and Nexus~\cite{juneja2025nexus} instead depend on static compiler analysis; in practice, deadlock-aware compilation~\cite{EDWAC} requires pessimistic co-mapping of related instructions and suffers from high complexity and state explosion under pipelining.

Current approaches cannot jointly deliver scalable, high-speed, low-overhead deadlock freedom.

\subsubsection{Tag Namespace Organization and Scaling}
Scalable temporal RDAs depend critically on tag-namespace organization.
A common limitation in prior systems is that tag/state growth scales with global program structure, which undermines both storage efficiency and matching latency.
TTDA~\cite{nikhil2002executing} encodes instruction identity together with dynamic instance context (e.g., loop iteration), creating $O(\text{instructions})$ pressure on matching structures for instruction identification.
WaveScalar~\cite{swanson2003wavescalar,swanson2007wavescalar} and TRIPS/EDGE~\cite{sankaralingam2003trips,sankaralingam2004trips} both couple instruction identity with dynamic execution context to preserve memory order, causing matching state to scale as $O(\text{instructions} \times \text{instances})$.
TIA and CDSDC~\cite{parashar2013triggered,zhu2025cdsdc} maintain explicit per-channel tags in each PE, so metadata cost grows with the number of concurrently active instruction instances.
Nexus~\cite{juneja2025nexus} carries an active-message
\(
\scriptsize
\left\langle
\begin{aligned}
R_1,R_2,R_3,\text{Next\_PC},\text{Opcode},\,
\text{Op1\_c},\text{Op2\_c},\text{Result},\text{Op1},\text{Op2}
\end{aligned}
\right\rangle
\normalsize
\),
and the tag must encode both instruction identity and source-PE context, resulting in $O(\text{instructions} \times \text{PEs})$ scaling.

Overall, this namespace growth becomes a fundamental barrier to scaling temporal RDAs to large programs.

\subsubsection{Safe Pipelining for Higher Frequency and Non-blocking Instruction Switching for Pipelined Operations}
Temporal RDAs time-share ALUs across many instructions, so unsafe pipelining and interleaving can create deadlock scenarios (e.g., Fig.~\ref{fig:mot}) and complicate compiler mapping beyond practical limits~\cite{EDWAC}.
Most designs \cite{zhu2025cdsdc,juneja2025nexus,parashar2013triggered}, therefore favor largely single-cycle datapaths to keep compiler~\cite{EDWAC} analysis tractable; however, this design choice constrains achievable clock frequency.
When deeper pipelining and aggressive interleaving are introduced, the state space grows rapidly, often leading to mapping failure in state-of-the-art deadlock-aware compilation flows~\cite{EDWAC}.
WaveScalar/WaveCache~\cite{swanson2003wavescalar,swanson2007wavescalar} and TTDA~\cite{nikhil2002executing} mitigate this issue through spill-based buffering for multi-cycle operations, enabling pipelined and interleaved execution at a higher frequency, but at substantial hardware and runtime overhead.

\subsubsection{Design Goals and Roadmap}
In summary, we target a temporal RDA that is simultaneously safe, high-performance, and efficient under resource-constrained multiplexed execution.
To this end, we formalize (Sec.~\ref{proof}) and analyze (Sec.~\ref{sec:mot}) resource-sensitive deadlock in temporal RDAs, then derive a general low-overhead protocol for deadlock avoidance (Sec.~\ref{protocol}).
Built on this theorem-backed safety foundation, we further improve efficiency through a receiver-local tagging scheme that exploits NoC locality (Sec.~\ref{sec:tag}) and a low-overhead pipelining/interleaving mechanism co-designed with the safety protocol (Sec.~\ref{sec:latency-hiding}).
Validated in real silicon, Ariadne enables safe PE-level resource sharing while delivering higher performance and efficiency, especially for energy-constrained systems.

\subsubsection{Generality of the Deadlock-Avoidance Technique}
{\color{micro}The protocol is ISA-level rather than Ariadne-specific: it assumes only triggered dataflow instructions, matching Riptide \cite{gobieski2022riptide}/Raccoon \cite{kong2025raccoon}-style and TIA \cite{parashar2013triggered}-style designs. TYR \cite{agarwal2024tyr}/TTDA \cite{nikhil2002executing} add context tags (e.g., loop-iteration) to distinguish dynamic instances; TYR's ISA carefully manages loop-iteration tags to avoid tag-induced deadlocks, but does not address deadlocks caused by PE-level resource sharing. Since these context tags add no wait dependencies when their update rules are deadlock-consistent, embedding them in Ariadne's tag domain introduces no extra deadlock source. Thus, priority demotion and tag-aware admission can be ported with lightweight bookkeeping.}

\section{Architecture Overview}

\subsection{Overall ISA}
Table~\ref{tab:isa} summarizes Ariadne ISA. 

$Arithmetic$ operators (unary and binary) are combinational: they fire when all required operands are present (and not predicated false) and emit a single result token. $Compare$ produces a boolean predicate that can guard subsequent operators. $Load$s and $store$s optionally accept a predicate and participate in an explicit memory-order chain. A $load$ consumes its address operands (base, offset) and, if present, a predicate, then emits the loaded data and forwards a new memory-order predicate. 
$Store$ acts similarly.
This explicit chaining enforces program order among memory operations without constraining the rest of the dataflow.

Control-flow operators are the foundation of generality. 
$Phibran-ch$ (\texttt{phi}) is a guarded merge with inputs ($pred$, $a1$, $a2$) and one selected output. For each dynamic instance, exactly one of $a1$ or $a2$ is expected to arrive (mutually exclusive control paths). 
$Steer$ implements guarded forwarding and loop exit: it consumes a data input and a predicate, and forwards the data only when the predicate is true; otherwise it consumes both inputs and produces no output.
$Steerrev$ is the reversed version of $Steer$, which forwards the data only when the predicate is false.
$Philoop/carry$ is a stateful operator and mediates values flowing into an inner loop. It has three inputs: $in0$ (loop-entry value), $in1$ (per-iteration value), and $pred$ (loop-continue predicate), and a two-state FSM:
\begin{itemize}[leftmargin=1.2em]
\item Init: wait for $in0$; upon arrival, latch $in0$, emit $in0$, and transition to InLoop. Other inputs are ignored in this state.
\item InLoop: wait for $in1$ and $pred$; if $pred$ is true, emit $in1$ and remain in InLoop; if $pred$ is false, consume $in1\&pred$, clear the latch, emit no value, and transition back to Init. 
\end{itemize}
This semantics forwards the entry value exactly once at loop entry, then forwards per-iteration values within the loop.

Each instruction has a unique tag, and every emitted token carries its producer’s tag.
For each instruction, the context encodes a three-entry operand map that specifies, per input port, the tag of the producer it consumes from. 

\begin{table}[]
\caption{Ariadne's Instruction Set Architecture (ISA).}
\resizebox{\linewidth}{!}{
\begin{tabular}{llll}
\toprule
\textbf{Operator} & \textbf{Category} & \textbf{Symbol}                 & \textbf{Semantic}                                                                              \\
\midrule
Binary ops        & Arithmetic        & \texttt{+,-,*,/,\textless{}\textless{}},~etc. & $a$ \texttt{op} $b$                                                                                     \\
Unary ops        & Arithmetic        & \texttt{$\sim$,!},~etc.                          &  \texttt{op} $a$                                                                                     \\
Load/Store ops    & Memory            & \texttt{ld,st}                           & \begin{tabular}[c]{@{}l@{}}$(pred)$ \texttt{ld} $base, offset$\\ $(pred)$ \texttt{st} $base, idx, val ,offset$\end{tabular} \\
Cmp         & Control Flow      & \texttt{pred}                            & $a$ \texttt{op} $b$                                                                         \\
Phibranch               & Control Flow      & \texttt{phi}                             & \texttt{phi} $pred,a1,a2$                                                                      \\
Philoop               & Control Flow      & \texttt{philoop}                             & \texttt{philoop} $pred,a1,a2$         \\
Steer & Control Flow      & \texttt{steer}                             & \texttt{steer} $pred,a1,a2$   \\
Steerrev & Control Flow      & \texttt{steerrev}                             & \texttt{steerrev} $pred,a1,a2$   \\
\bottomrule
\end{tabular}}
\label{tab:isa}
\end{table}

\begin{figure*}
    \centering
    \includegraphics[width=0.9\linewidth]{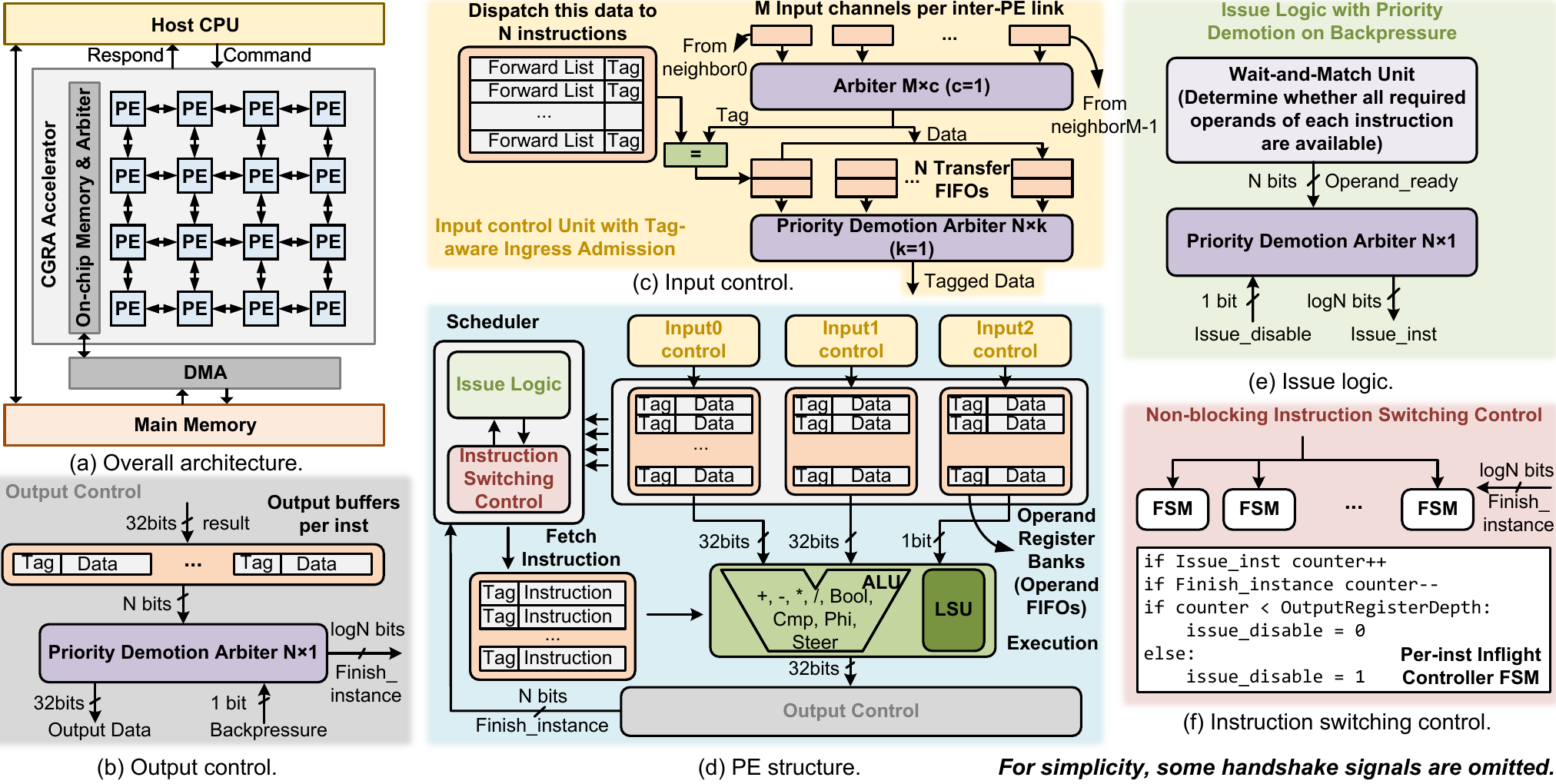}
    \caption{{\color{black}Architecture overview.}}
    \label{fig:arch}
\end{figure*}

\subsection{Ariadne PE Model}\label{model}

Fig.~\ref{fig:arch} shows the Ariadne PE microarchitecture. {\color{black}Our PE builds on TIA \cite{parashar2013triggered} and adds mechanisms for both correctness and efficiency.}
Each PE time-multiplexes $N$ instructions, and each instruction supports up to three input operands and one output. Execution follows a dataflow discipline: an instruction becomes ready when all required operands are valid and its egress has credit. Once fired, its result is written to a per-instruction output buffer and atomically multicast to all configured consumers when they are ready to accept it.
{\color{black}At the receiver, operands are identified not only by local tag but also by physical ingress. Each ingress path is bound to exactly one neighbor PE (e.g., 9 neighbors imply 9 distinct ingress paths). As a result, sharing occurs only among different instructions from the same neighbor, not across neighbors.}

\begin{figure}
    \centering
    \includegraphics[width=1\linewidth]{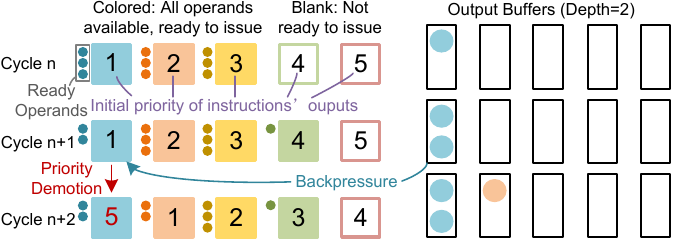}
    \caption{An example of mechanism 1. If the output buffer of an instruction becomes full (back pressure), its arbitration priority is demoted to the lowest level.}
    \label{fig:pd}
    \vskip -3ex
\end{figure}

{\color{black}
Ariadne employs a two-stage, tag-directed receive pipeline to decouple inter-PE arrival from local operand binding.  The PE has $P = 3$ operand ports,  each port contains $N$ per-instruction operand registers and accepts tokens from $M$ neighbor-facing input channels.
There are $N$ transfer FIFOs (one logical queue per local instruction tag) between each operand port and input channels to absorb link latency and provide per-neighbor backpressure. 
In Stage 1, up to $c$ tokens per port are admitted from input channels into transfer FIFOs each cycle. In Stage 2, up to $k$ transfer FIFOs per port are serviced; tokens are deposited into destination operand registers according to the compiler-generated transfer list. A token remains at at FIFO head until all target operand registers acknowledge receipt, enabling efficient intra-PE replication without high-fan-in muxes or centralized critical-path arbitration. 
In Ariadne’s baseline, $c=k=1$, which minimizes wiring, arbitration, and timing pressure while still preserving overlap across the three ports; parameters are configurable.}

\subsection{Ariadne NoC Model}
Ariadne uses a neighbor-to-neighbor NoC: each PE has point-to-point links to its eight adjacent tiles (N, NE, E, SE, S, SW, W, NW) plus a local self port. 
By querying the routing configurations with tag, each emitted token is multicast to selected neighbor links. 
Multi-hop communication is realized by compiler-placed forwarders.
Also our design can be easily extended to a router-based NoC by abstracting each router into a dedicated PE that only holds ADD-with-0 instructions to replicate and multicast its original inputs.



\section{Deadlock-free Runtime Protocol}\label{protocol}

\subsection{Mechanism 1: Priority Demotion}
The first potential deadlock originates from the interaction between \emph{bounded operand FIFOs} and a \emph{fixed scheduling priority}.
When multiple ready instructions/data compete for issue,
a fixed-priority arbiter may repeatedly select one producer whose outputs cannot be drained, while others that could relieve congestion remain stalled, causing a local circular wait even though free slots exist elsewhere.
As queues fill up, all ready–valid signals are deasserted and
forward progress ceases.

To break this, we introduce a
\emph{priority demotion under backpressure}.
For issue-arbitration, the arbiter maintains a dynamic priority order for all resident instructions:
\begin{itemize}[leftmargin=1.2em]
  \item Whenever an instruction fails a ready–valid handshake on its output channel (i.e., the downstream path is back-pressured), its priority is demoted to the \emph{lowest} level;
  \item When an instruction successfully issues and completes a transfer, all priorities remain \emph{unchanged}.
\end{itemize}
Fig. \ref{fig:pd} depicts an example.
This rule ensures that once an instruction encounters a blocked output, it yields execution to other ready instructions, allowing downstream buffers to drain.

\textit{Applications of Priority Demotion:}
While the above issue-arbitration is the most intuitive illustration, the same mechanism is applied in another two key arbitration points (Fig. \ref{fig:arch}) within the temporal RDA to ensure deadlock-free progress:
\begin{itemize}[leftmargin=1.2em]
    \item {\color{black}Transfer FIFO to operand registers (input control):} {\color{black}When tokens leave a transfer FIFO into an instruction’s operand registers, backpressure occurs when destination operand FIFOs/registers deassert \texttt{ready}. Priority demotion makes blocked transfers temporarily yield, so other tags/instructions with asserted \texttt{ready} can proceed.}
    \item {\color{black}Instruction issue arbitration (issue logic):} {\color{black}The arbiter selects one ready instruction to issue. If its result path (result register / output buffer) deasserts \texttt{ready}, the instruction is demoted, preventing repeated over-selection of a blocked producer and breaking local circular waits.}
    \item {\color{black}Output selection to downstream PEs (output control):} {\color{black}When multiple ready tokens compete for inter-PE links, each link’s downstream input channel drives \texttt{ready}. If a chosen link is not ready, that token/flow is demoted and alternative ready links are served, which works jointly with tag-aware ingress admission to avoid partial-match accumulation.}
\end{itemize}

\begin{figure}
    \centering
    \includegraphics[width=1\linewidth]{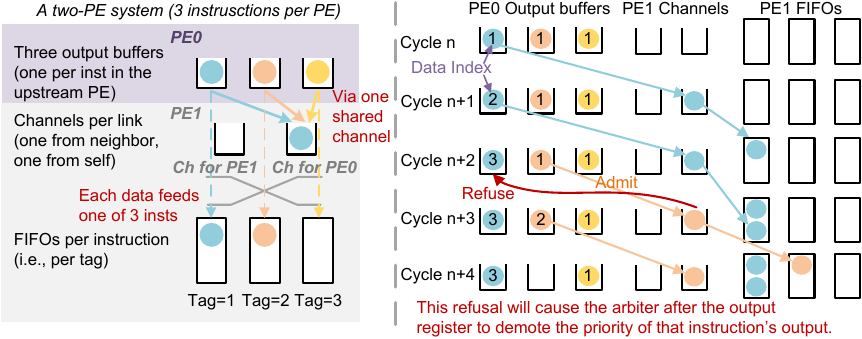}
    \caption{An example of mechanism 2. The channel and FIFO must not be fully occupied by data of the same tag. When only one slot remains across them, data with the same tag is refused, while a different tag is admitted.}
    \label{fig:ta}
\end{figure}

\begin{figure}
    \centering
    \includegraphics[trim=-1 0 0 0,width=1\linewidth]{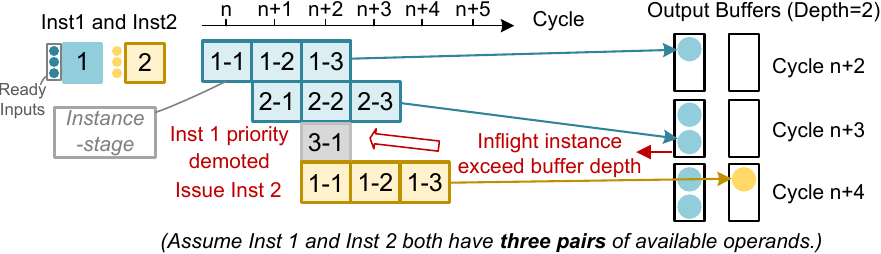}
    \caption{New instructions can be issued without waiting for the current multi-cycle inst to complete. A new instance of a multi-cycle inst can be issued if the number of its in-flight instances is less than the depth of its output buffer; otherwise, the PE switches to other available instructions. 
}
    \label{fig:sw}
    \vskip -2ex
\end{figure}

{\color{black}Backpressure is uniformly implemented with local \texttt{valid}/\texttt{ready} handshaking across the three cases above. A PE does not need global buffer visibility; it only monitors the \texttt{ready} signal on the currently selected path. In all cases, a failed handshake (\texttt{valid}=1, \texttt{ready}=0) is treated as backpressure and triggers local priority demotion.}



\subsection{Mechanism 2: Tag-Aware Ingress Admission}
A second, subtler form of deadlock arises when multiple instructions share a common physical input channel, meaning tokens with different \emph{tags} are time-multiplexed through the same FIFO.
Even when all local FIFOs are sufficiently deep, the lack of coordination between the shared channel and the readiness of the target operand FIFOs can still cause a circular wait.

To remove this hazard, we introduce a
\emph{Tag-Aware Ingress Admission} mechanism.
Before an input channel accepts a token from its upstream producer, it inspects the token’s tag $t$ to determine the set of target operand FIFOs, denoted as $\text{Consumers}(t)$.
The token is accepted \emph{only if} every corresponding operand FIFO has at least one free slot, i.e., the channel ($C$) and its corresponding FIFO should not fully occupied by data of the same tag; otherwise, the channel asserts back-pressure to the producer, triggering the \emph{priority demotion} policy.
Formally, the enable condition is:
{\setlength{\abovedisplayskip}{4pt}\setlength{\belowdisplayskip}{4pt}\setlength{\abovedisplayshortskip}{2pt}\setlength{\belowdisplayshortskip}{2pt}%
\[
  \textit{accept(tag }t\textit{)} =
  \bigwedge_{v \in \text{Consumers}(t)}
    \neg FIFO^{(v)}_\text{full} \&\&
    \neg C_\text{full}
\]
}
This serves a similar intuitive purpose as virtual-channel flow control: ensuring a token is injected only when its
downstream storage is guaranteed.
When both the channel and its FIFO are nearly full, \emph{write-through} is permitted only if the in-channel token and the incoming token have different tags, and the FIFO corresponding to the in-channel token’s tag is not full; otherwise, the incoming token is refused.

As shown in Fig. \ref{fig:ta}, each input channel performs a simple combinational check over the ready signals of all operand FIFOs corresponding to that tag.
If at least one operand FIFO is full, the hardware deasserts
\textit{ready} on the channel and rejects the token.

In combination with Priority Demotion, it converts implicit circular waits into transient stalls that automatically drain once any consumer makes progress, thus eliminating the remaining source of deadlock in the PE network.

\section{Receiver-Local Tag Namespace}

\label{sec:tag}
\subsection{Tag Format and Allocation}
Unlike applying a global tag to instructions, which is resource-consuming and shows poor scaling, we develop a local-tag scheme.
Each token carries a {\em two-field} tag
\(
\langle \textit{Src}, \textit{LID}\rangle
\)
that is interpreted {\em only} by the physical PE that receives the token.

\begin{itemize}
  \item \textbf{Src}.  
        Identifies the \emph{input link} on which the token arrives.  
        We implement a \(9\)-port router (N, NE, E, SE, S, SW, W, NW, Local) to support both Manhattan and diagonal dataflows on a 2-D mesh, hence \(\lceil\log_2 9\rceil = 4\) bits suffice across all network sizes.
  \item \textbf{LID}-Local Instruction Descriptor ($\log_2 R$ bits).  
        Encodes the instruction row in each PE.  
        $R$ is provisioned statically per PE based on instruction buffer depth; we use $R{=}16$ throughout, so LID consumes only 4 bits.
\end{itemize}

No additional fields (thread, wave, loop-instance, {\it etc.}) are required; all global dynamic context is collapsed into the finite capacity of the receiver.
\textbf{Tag width} is therefore bounded by
\(
|\textit{tag}| = \lceil\log_2 9\rceil + \lceil\log_2 R\rceil = 8 \text{ bits}.
\)
This upper bound is independent of the number of PEs, threads, or total instructions.

\subsection{Scalable Composition: Scale-Up and Out}
Our receiver-local tag namespace remains constant under both architectural scaling regimes.

\textit{Scale-up (larger 2-D fabrics)}.
{\color{black}{\color{black}Growing the array increases hop distance but does not increase a PE’s logical input directions. Ariadne uses neighbor-only physical links; tokens from distant PEs are delivered via multi-hop routing and enter the destination PE through the same fixed set of neighbor-facing ingress ports. Therefore, the $Src$ field remains constant-width. The $LID$ depends only on the number of instructions per PE, not on fabric size.}}

\textit{Scale-out (multi-chip via shared memory).}
Cross-chip transfers enter the consumer PE through designated memory address and are interpreted exactly like on-chip tokens. No chip ID, global wave ID, or instance number is added to the tag.

Thus, both scale-up/out introduce new communication paths but do not expand the tag namespace, preserving constant tag width and matching semantics across configurations.

\section{Non-blocking Instruction Switching}\label{sec:latency-hiding}
In the naive PE, multi-cycle operations are handled as follows: an operation is selected when its inputs are valid and the output register is ready. The PE then waits for the computation to complete and the result to be accepted by the output register before consuming inputs and selecting the next instruction. This conservative scheme underutilizes resources.

To improve utilization, we introduce a \emph{non-blocking instruction switch} scheme. In this scheme, once a multi-cycle instruction is issued, the PE immediately consumes its inputs and switches to execute another ready instruction without waiting for the computation to complete. This allows overlapping computations and hides instruction latency.

However, since the ALU resources are shared among instructions, naive instruction switching can introduce deadlocks similar to input channel contention. For example, consider a multi-cycle \texttt{fmul} ALU shared by two instructions. With an output register depth of 4, over-issuing one instruction 5 times can block its register and leave a token in the \texttt{fmul} register in the ALU. Consequently, the second instruction cannot forward its inputs, resulting in a deadlock.

To prevent such deadlocks, we apply a similar technique to the tag-aware ingress admission, depicted in Fig.~\ref{fig:sw}. Each instruction maintains a state counter tracking the number of in-flight instances. The PE only issues the instruction if the counter is less than the depth of its output register. This ensures that no instruction can overfill its output register, eliminating deadlocks while enabling non-blocking execution and improving PE utilization.

\section{Evaluation}
\subsection{Hardware and Toolchain Implementation}\label{sec:hwenv}
\begin{figure}
    \centering
    \includegraphics[width=0.6\linewidth]{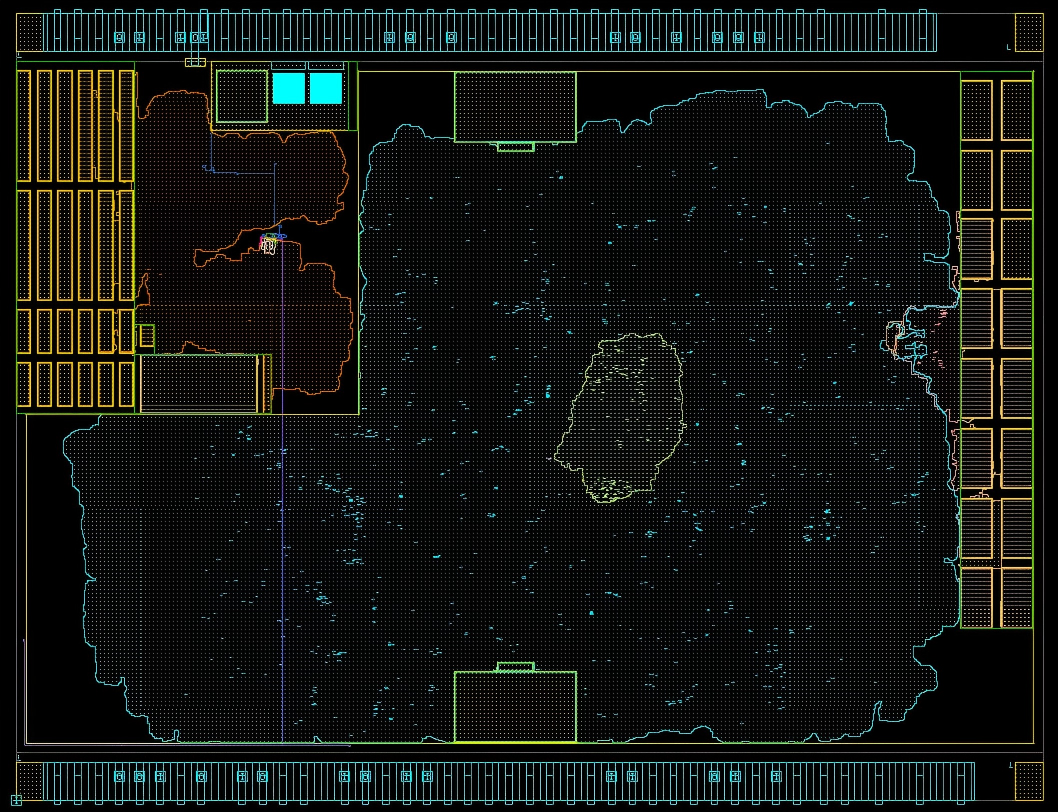}
    \caption{The P\&R result of Ariadne. }
    \label{fig:layout}
\end{figure}

Ariadne is fully implemented in Verilog, interacting with a RISC-V SoC through the AXI-4 bus, and Ariadne is synthesized using Synopsis Design Compiler 2023 at the TSMC 28$nm$ technology node.
We place and route Ariadne using ICC 2016 and ICC2 2018 at 28$nm$.
Fig.~\ref{fig:layout} shows the final layout of Ariadne.
After the P\&R, Ariadne core reaches a frequency of 400MHz with an area of 1.62$mm^2$.
A Scala-based cycle-accurate simulator has also been developed for fast evaluation of Ariadne.
All the behaviors of Ariadne are modeled, including FIFOs, routing, arbiters, and memory ports.
The simulator has been compared against our Verilog simulation and the FPGA prototype synthesized on the Xilinx VCU128 evaluation board, demonstrating its correctness.

{\color{black}
\subsection{Compilation Framework}
Target applications are written in C and compiled by Clang into LLVM IR, then translated to Ariadne IR and lowered to a CGRA-oriented DFG (DOT).
The DFG can be mapped by any generic mapper onto Ariadne hardware descriptions (PE capabilities and NoC topology).
We use an MCTS-based unified placement-routing engine for final mapping.

}

\subsection{Methodology}
{\color{micro}We compare Ariadne with CDSDC~\cite{zhu2025cdsdc} and Nexus~\cite{juneja2025nexus}, two state-of-the-art temporal dynamic RDAs. Their foundational TIA hardware model is publicly available\footnote{{\color{micro}\url{https://github.com/arcade-lab/tia-infrastructure}}}. For a fair post-layout comparison, we re-implement CDSDC and Nexus in the same technology node, match their ALU counts to Ariadne, and report their post-layout area and power.}
For CDSDC and Nexus, we re-implement EDWAC~\cite{EDWAC}, a deadlock-aware compiler specific for TIA-based architectures.
For benchmarks, we choose the Machsuite~\cite {reagen2014machsuite}, PolyBench~\cite{pouchet2012polybench}, AI kernels (gemm, SPMV), data compression kernel (KMP), and the genomic processing kernel (Needleman-Wunsch (nw)), which cover both regular and irregular workloads, giving a complete comparison.
Our key evaluation metrics include performance, area, power, and scalability.

\begin{table}[]
\caption{Ariadne's Chip Summary.}
\resizebox{\linewidth}{!}{
\begin{tabular}{llll}
\toprule
\textbf{Components} & \textbf{Area($\mu m^2$)} & \textbf{Power($mW$)}                                                                        \\
\midrule
Accessible PE unit (APU)       & 38864.7418        & 5.105                                                                                \\
PE unit (PU)       & 37162.38381        & 5.035                                        \\
PE topology (PT)    & 15084.8459            & NA\\
SRAM (128KB)         & 245355.8542      & 6.54\\
Array-level logic (ALL) & 245377.316 & NA\\
AXI-4 receiver (AR) &260.385999&0.0267\\
Total (12 APUs+24 PUs+1 PT+1 SRAM+1 ALL+1 AR)               & 1622592.085      & 191.502                                                                     \\

\bottomrule
\end{tabular}}
\label{tab:summary}
\end{table}

\begin{table}[t]
\caption{Chip Resource Comparison.}
\resizebox{\linewidth}{!}{
\begin{tabular}{llll}
\toprule
\textbf{Architectures} & \textbf{Area($\mu m^2$)} & \textbf{Power($mW$)} & \textbf{Frequency($MHz$)}                                                                       \\
\midrule
Ariadne       & 1622592.085        & 191.502 & 400                                                                              \\
CDSDC       & 1098696.306        & 197.991 &   280                                     \\
Nexus    & 1114296.456           & 176.778 & 280\\

\bottomrule
\end{tabular}}
\label{tab:circuit}
\end{table}

\subsection{Results}
\subsubsection{Ariadne Implementation Summary}
Table.~\ref{tab:summary} summarizes the area and power details of Ariadne.
The implemented Ariadne core contains a $6\times6$ PE array and an AXI-4 receiver.
In the PE array, we implement a heterogeneous PE architecture, in which 12 accessible PE units are capable of both accessing the memory bank and computing and are located at the bottom 2 rows of the PE array, while the other 24 PE units are computing-only PEs.
Each PE holds 16 instructions operating on the 32-bit integer operands, and in total, the whole PE array can accommodate applications whose instruction number is less than 576.
Overall, the Ariadne PE array occupies nearly $84.6\%$ of the total area and consumes $95.1\%$ of total power.
A comparison table of the frequency, power, and area of Ariadne, CDSDC, and Nexus is listed in the Table.~\ref{tab:circuit}.
{\color{micro}This comparison should be interpreted together with operating frequency: Ariadne is implemented at 400MHz, whereas CDSDC and Nexus are evaluated at 280MHz.
Since a higher target frequency generally increases area during chip implementation, Ariadne's cost is lower under a matched-frequency setting; when synthesized at 280MHz, Ariadne occupies $1133045.480~\mu\mathrm{m}^2$, which is just $3.13\%$ larger than CDSDC/TIA and $1.68\%$ larger than Nexus.}
Sec.~\ref{discuss} details the inherent reason for this frequency gap.

\subsubsection{Ariadne Outperforms Baselines in Cycle Count}
\begin{figure}
    \centering
    \includegraphics[width=1\linewidth]{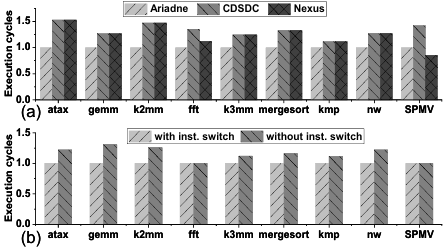}
    \caption{(a) The comparison of execution cycle counts of different architectures normalized to Ariadne, (b) The ablation study of Ariadne with/without the instruction switching. }
    \label{fig:perf}
\end{figure}

Fig.~\ref{fig:perf}(a) shows the performance comparison in execution cycles with the CDSDC machine and the Nexus machine across 9 regular and irregular workloads.
On geomean, Ariadne outperforms the CDSDC machine by 1.33$\times$ and outperforms the Nexsus machine by 1.23$\times$. The end-to-end performance advantage is about {$1.76\times$} over Nexus and {$1.90\times$} over CDSDC (considering frequency).
In the regular workloads, in which no dynamic memory access is present, we observe that the Nexsus machine runs nearly as fast as the CDSDC machine, and the Ariadne shows great performance gain compared to both.
This gain mainly comes from Ariadne's deadlock freedom, which enables more flexible and distributed mappings. In contrast, CDSDC and Nexus often require related instructions from the same basic block to be mapped onto the same PE to avoid shared-channel deadlocks in state-of-the-art compilers, which limits parallelism.


On the SpMV benchmark, Ariadne outperforms CDSDC but does not match Nexus.
{\color{micro}This gap stems from memory behavior: Nexus is specifically optimized for applications with unpredictable random memory accesses, whereas Ariadne currently enforces a strict ordering on memory operations to preserve its general deadlock-free execution model.
Integrating efficient random memory access support into Ariadne without compromising deadlock freedom is a promising direction for future work.}

{\color{black}
\subsubsection{CPU Baseline Comparison}
To further contextualize the practical performance of Ariadne, we include a CPU baseline in the evaluation. The CPU baseline is an AMD Xilinx MicroBlaze V soft processor, configured using Vitis and clocked at 400\,MHz (same as Ariadne).
\begin{figure}
    \centering
    \includegraphics[trim=-13 0 0 0,width=1\linewidth]{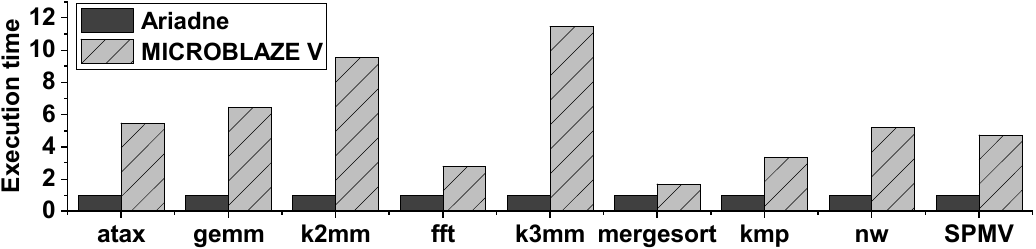}
    \caption{Performance comparison against the CPU baseline.}
    \label{fig:cpu}
    \vskip -3ex
\end{figure}
Fig.~\ref{fig:cpu} shows the performance comparison.
Across the evaluated workloads, Ariadne achieves a 4.85$\times$ geometric-mean speedup over the CPU baseline. Ariadne sustains higher throughput by exploiting fine-grained dataflow parallelism and reducing control overhead in irregular execution regions.
}

\subsubsection{The Safe Instruction Switching Enhances the Performance}
We dive into the influence of our safe instruction switching scheme.
We make multi-cycle instructions consume 4 cycles, a typical pipeline for complex instructions like memory operations.
In the naive version of Ariadne, the PE cannot switch to other instructions unless the multi-cycle instruction is finished, while in the enhanced version, the multi-cycle instruction can be safely pipelined, and the PE can safely switch its execution.
Fig.~\ref{fig:perf}(b) shows the ablation result.
The enhanced Ariadne version outperforms the naive version by 1.15$\times$ due to the switching of instructions.
Worth mentioning, in some of the benchmarks, the enhanced version provides merely improvements since the dynamic memory alias is the main bottleneck rather than the multi-cycle instructions.

\subsubsection{Ariadne Shows Higher Efficiency}
We also compare the power and area efficiency of Ariadne to the SOTA spatial-temporal accelerators.
Fig.~\ref{fig:eff} shows the results.
Ariadne shows a 1.91$\times$ higher power efficiency compared to the CDSDC machine and a 1.62$\times$ higher power efficiency compared to Nexus.
The runtime protocol and the instruction switching make the multi-cycle execution of instructions and pipeline register insertion possible and lead to a higher frequency.
The largest area of Ariadne is the side effect brought by the insertion of pipeline registers. The overhead of our scheduler and tag-aware admission is small (See Sec.~\ref{overhead}).
Therefore, Ariadne features the highest power efficiency.
The same observation is also found in the area efficiency, in which Ariadne shows a 1.28$\times$ higher area efficiency compared to the CDSDC machine and a 1.2$\times$ higher area efficiency compared to Nexus.

\subsubsection{Discussion: Latency, Performance, and Efficiency vs. TIA-style and Nexus}\label{discuss}
{\color{black}
Ariadne safely supports instruction switching under deadlock-free runtime control, so long-latency operations can be pipelined and overlapped. Backpressure detection and priority demotion are not on the critical path in our implementation; they add only lightweight control logic (arbiter/comparator logic) compared with multiplier/divider paths. 
This increases frequency and utilization simultaneously.

In contrast, the frequency of TIA-based architectures is lower than that of Ariadne.
Although pipelining is possible in both CDSDC and Nexus, it brings the state explosion in the deadlock-aware mapping process, leading to severe mapping failure.
As shown in EDWAC~\cite{EDWAC}, the compiler suffers from state explosion; therefore, applying the same pipelining strategy to CDSDC and Nexus is currently impractical for state-of-the-art compilers.

\begin{figure}
    \centering
    \includegraphics[width=1\linewidth]{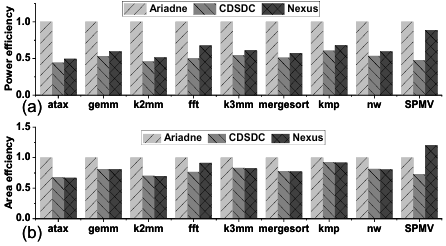}
    \caption{(a) The comparison of power efficiency of different architectures, (b) The comparison of area efficiency of different architectures. Both are normalized to Ariadne. }
    \label{fig:eff}
\end{figure}

\begin{figure}
    \centering
    \includegraphics[trim=-13 0 0 0,width=1\linewidth]{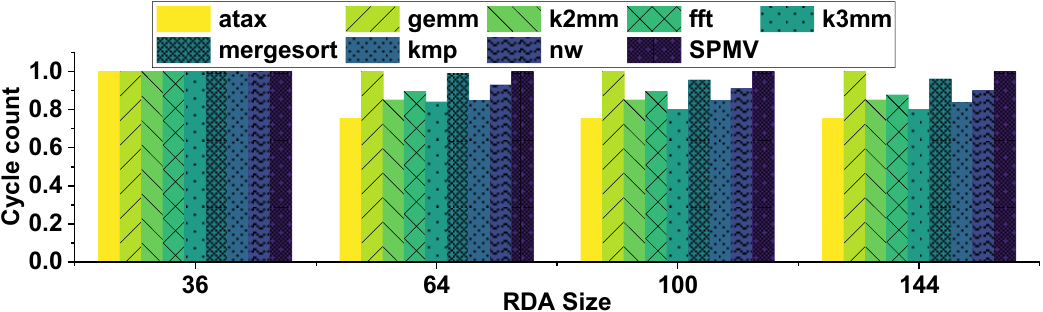}
    \caption{{\color{black}Sensitivity study of scaling the size RDA up. }}
    \label{fig:scale}
\end{figure}

Although priority demotion may occasionally delay a single instruction, removing it can reintroduce deadlock and cause much larger system-level throughput loss. Thus, deadlock-free switching plus flexible mapping is the better global tradeoff.

Consistent with Fig.~\ref{fig:eff}, Ariadne achieves higher practical efficiency than prior designs: energy efficiency improves by \textbf{$1.62\times$} over Nexus and \textbf{$1.91\times$} over CDSDC (TIA-style baseline), while area efficiency improves by \textbf{$1.20\times$} over Nexus and \textbf{$1.28\times$} over CDSDC. The effective end-to-end performance advantage is about \textbf{$1.76\times$} over Nexus and \textbf{$1.90\times$} over CDSDC (considering frequency).
}

{\color{micro}For ablation, disabling either priority demotion or tag-aware admission leads to deadlock, so these two correctness mechanisms cannot be removed independently for a cycle-only comparison; local tags do not affect cycles. We therefore isolate instruction switching, which improves cycles by \textbf{$1.15\times$} over naive no-switching.}

\subsubsection{\textcolor{black}{Spatial Scaling Saturation and the Need for Resource Sharing}}
We further explore the influence of time-multiplexity by scaling the size and depth of the Ariadne PE array to see the impact on execution cycles.
By gradually increasing the size of the PE array from $6\times6$ to $12\times12$, the performance increases gradually, as depicted in Fig.~\ref{fig:scale}.
However, the slope is not as steep as the slope of the array size increase.
This is because, although the DFG size is larger than the array size, the key parallelizable nodes are only part of the DFG.
So simply spreading the DFG using the spatial architecture may underutilize the resources, revealing the potential of adopting a temporal architecture.
Increasing the instruction capacity per PE has no effect on the performance, but it can increase the capability of accommodating larger applications.

{\color{black}For comparison, enabling a spatial CGRA to hold all evaluated benchmarks requires at least 374 PEs, corresponding to about $2.94\,mm^2$ area and about $300\,mW$ power (pre-implementation) \cite{kong2025raccoon}. This is $1.81\times$ larger in area and $1.57\times$ higher in power than our design, while not delivering a substantial performance gain.


}

{\color{micro}
\subsubsection{Overhead Scalability}\label{overhead}
Our additional hardware mainly comes from extra round-robin arbiters (instruction side and input-port side) and a small number of input-port comparators.
To quantify this overhead, in our synthesized design, 16$\times$ total FIFO is about $2646\,\mu m^2$, a round-robin arbiter is about $95\,\mu m^2$, 16$\times$ total comparator with registers is about $1006\,\mu m^2$ in each input port. While an ALU is about $21572\,\mu m^2$.
These numbers indicate that the added control logic is small relative to the dominant compute/buffering blocks.
From a scaling perspective, arbiter/comparator logic grows as $O(N)$ gates with $O(logN)$ latency \cite{6373746}\cite{1205968}, and we add only $M$ extra $logN\times logM$-bit comparators, where $M$ is the number of neighboring PEs and $N$ is the number of instructions per PE. The complexity of the proposed mechanisms (e.g., priority demotion and tag-aware admission) is independent of the PE count, and our scaling path does not require additional buffering or higher fanout. Both theory and measurements indicate that these mechanisms are not the primary bottleneck. 
Overall, the queue/register scaling behavior remains essentially the same as TIA, while our incremental area/power overhead is limited to a small amount of additional arbitration and comparison logic.  }

\subsubsection{Compiler Complexity Discussion}
{\color{micro}Moving deadlock avoidance to hardware substantially reduces mapping complexity. Ariadne's mapper only checks functional legality---whether nodes are placed on capable function units, edges are routed through valid connections. In contrast, software-only deadlock avoidance such as EDWAC~\cite{EDWAC} must analyze resource races from operation-path timing gaps, route-path timing gaps, runtime uncertainty from instruction/control-flow ordering, and downstream buffer lengths around shared resources. 
These runtime-dependent constraints make compilation much harder: Ariadne compilation completes within hundreds of seconds, while EDWAC takes hours (3959s for gemm, 10742s for kmp) and fails on Needleman--Wunsch.

}







\section{Deadlock Formalisation and Proof Sketch}\label{proof}
\label{sec:proof}

\vspace{2pt}
\subsection{Scope and Assumptions.} Our proof targets semantically correct DFGs, finite applications, and the Ariadne PE model defined below.

\noindent\textbf{Semantically correct DFG ($D$):}  
      
      {\color{micro}
        \begin{definition}[DFG Grammar]
        \begin{align*}
        D \;::=\; & \mathsf{nil} \\
          \mid\ & \mathsf{exec}(inst, D_{rest}) \\
          \mid\ & \mathsf{dowhile}(\vec{i}_\phi, D_{body}, inst_c, \vec{i}_{sr}, D_{rest}) \\
          \mid\ & \mathsf{branch}(inst_c, \vec{i}_s, \vec{i}_{sr}, D_{then}, D_{else}, \vec{i}_{pb}, D_{rest})
        \end{align*}
        
        where:
        \begin{itemize}
            \item $inst$ and $inst_c$ are non-control instructions;
            \item $\vec{i}_\phi$ is the list of philoop instructions;
            \item $\vec{i}_s$ is the list of steer instructions;
            \item $\vec{i}_{sr}$ is the list of steerrev instructions;
            \item $\vec{i}_{pb}$ is the list of phibranch instructions;
            \item $D_{body}, D_{rest}, D_{then}, D_{else}$ are sub-DFGs.
        \end{itemize}
        \end{definition}

        \begin{definition}[DFG Prefix Decomposition]
        A DFG admits a \emph{prefix decomposition} $D = \vec{H} \cdot D_0$, where $\vec{H}=\langle H_1,\ldots,H_m\rangle$ is a sequence of head nodes and $D_0$ is the remaining tail DFG:
        
        \begin{align*}
        H_i \;::=\; & \mathsf{exec}(inst) \\
          \mid & \mathsf{dowhile\_head}(\vec{i}_\phi, D_{body}, inst_c, \vec{i}_{sr}) \\
          \mid & \mathsf{branch\_head}(inst_c, \vec{i}_s, \vec{i}_{sr}, D_{then}, D_{else}, \vec{i}_{pb})
        \end{align*}
        
        The operator $\cdot$ links heads through the $\mathsf{rest}$ field:
        
        \[
        \vec{H} \cdot D_0 = H_1 \xrightarrow{\mathsf{rest}} H_2 \xrightarrow{\mathsf{rest}} \cdots \xrightarrow{\mathsf{rest}} H_m \xrightarrow{\mathsf{rest}} D_0 .
        \]
        \end{definition}

        \begin{definition}[Parent DFG]
        A DFG $PD$ is a parent of $D$ if one of its child DFGs contains $D$ after a prefix decomposition:
        \[
        \exists D' \in \{D_{body},D_{then},D_{else}\},\; \exists \vec{H}:\quad D' = \vec{H} \cdot D .
        \]
        \end{definition}

        \begin{definition}[Predecessor Node]
        Given $D'=\vec{H}\cdot D$ with $\vec{H}=\langle H_1,\ldots,H_m\rangle$, the predecessor nodes of $D$ are the tail nodes of the skipped heads:
        \[
        PN(D)=\langle tail(H_1),\ldots,tail(H_m)\rangle .
        \]    
            
        \end{definition}

        \begin{definition}[Parent Head]
        The parent heads of $D$ are the entry nodes supplied by its parent construct:
        \[
        PH(D)=
        \begin{cases}
        \vec{i}_\phi, & \text{if } PD \text{ is a do-while loop},\\
        \vec{i}_s, & \text{if } PD \text{ is a branch and } D \subseteq D_{then},\\
        \vec{i}_{sr}, & \text{if } PD \text{ is a branch and } D \subseteq D_{else}.
        \end{cases}
        \]
            
        \end{definition}

        \begin{definition}[Parent Backedge]
        The parent backedge is $PB(D)=\vec{i}_\phi$ when $D$ is nested in a do-while parent, and $PB(D)=\emptyset$ otherwise.

        \end{definition}

        \begin{definition}[Well-Formed DFG]
        A DFG $D$ is \emph{well-formed} if each recursive construct satisfies the following constraints:

        {\raggedright\paragraph{\textbf{Do-While Loop ($\mathsf{dowhile}(\vec{i}_\phi, D_{body}, inst_c,\allowbreak \vec{i}_{sr}, D_{rest})$).}}\mbox{}\par}
        \begin{itemize}
            \item \textit{Predicate.} $\vec{i}_\phi$ and $\vec{i}_{sr}$ share the predicate generated only by $inst_c$.
            \item \textit{Entry.} Inputs to $D_{body}$, $inst_c$, $\vec{i}_{sr}$, and $\vec{i}_\phi$'s back edges originate inside the loop; $\vec{i}_\phi$'s forward inputs come from loop $PN$ and $PH$.
            \item \textit{Exit.} Outputs of $D_{body}$, $inst_c$, and $\vec{i}_\phi$ stay inside the loop, while $\vec{i}_{sr}$ exits to the loop's $PB$ and $D_{rest}$.
        \end{itemize}

        {\raggedright\paragraph{\textbf{Branch ($\mathsf{branch}(inst_c, \vec{i}_s, \vec{i}_{sr},\allowbreak D_{then}, D_{else}, \vec{i}_{pb}, D_{rest})$).}}\mbox{}\par}
        \begin{itemize}
            \item \textit{Predicate.} $\vec{i}_s$, $\vec{i}_{sr}$, and $\vec{i}_{pb}$ share the predicate generated only by $inst_c$.
            \item \textit{Entry.} $D_{then}$ is entered through $\vec{i}_s$, $D_{else}$ through $\vec{i}_{sr}$, and $\vec{i}_{pb}$ consumes from $inst_c$, $D_{then}$, and $D_{else}$; $inst_c$, $\vec{i}_s$, and $\vec{i}_{sr}$ take inputs from the branch's $PN$ and $PH$.
            \item \textit{Exit.} Values produced in $D_{then}$ and $D_{else}$ either stay within their own arm or flow to the merge node $\vec{i}_{pb}$; after merging, $\vec{i}_{pb}$ forwards results to $PB$ and $D_{rest}$.
        \end{itemize}

        {\raggedright\paragraph{\textbf{Exec ($\mathsf{exec}(inst, D_{rest})$).}}\mbox{}\par}
        \begin{itemize}
            \item \textit{Entry/Exit.} $inst$ takes inputs from the Exec's $PN$ and $PH$, and outputs to its $PB$ and $D_{rest}$.
        \end{itemize}
        \end{definition}

        }
      
\noindent\textbf{Finite application:}  
      The DFG eventually terminates: external inputs cease and all loop bounds are finite.

\medskip
\noindent\textbf{PE hardware model.}
We use the Ariadne PE baseline model for proof, but made a simplification that collapses the transfer FIFO and the input register in Section~\ref{model} into a so-called operand FIFO (simply the input register). 

\subsection{System Description and Definitions}

\noindent\textbf{Notation.}
\emph{Loop}: a do-while head defined above (without $D_{rest}$) in the well-formed DFG; \emph{Circle}: strongly connected component in DFG;
$\phi$: a philoop node in $\vec{i}_\phi$; $\sigma$: steerrev node in $\vec{i}_{sr}$; idle: an instruction state with at least one input missing; ready: an instruction state with all inputs ready and downstream FIFO ready; blocked: an instruction state with all inputs ready but downstream FIFO full.

{\color{micro}
\begin{definition}[Execution of a Well-Formed DFG]
Execution starts from an initial state where all internal FIFOs are empty and all $\phi$ nodes are initialized.
A top-level DFG is executable if it satisfies the corresponding activation rule:

\begin{align*}
\mathsf{activate}(\mathsf{exec}(inst, D_{rest})) &= \mathsf{fire}(inst) \\
\mathsf{activate}(\mathsf{dowhile}(\vec{i}_\phi, \ldots)) &= \bigwedge_{i \in \vec{i}_\phi} \mathsf{fire}(i, 0) \\
\mathsf{activate}(\mathsf{branch}(inst_c, \vec{i}_s, \vec{i}_{sr}, \ldots)) &= \mathsf{fire}(inst_c) \\
&\quad \land \bigwedge_{i \in \vec{i}_s \cup \vec{i}_{sr}} \mathsf{data}(i, 0)
\end{align*}

Here, $\mathsf{fire}(i,n)$ means instruction $i$ fires after receiving a token on port $n$, $\mathsf{data}(i,n)$ means port $n$ of $i$ holds data, and $\mathsf{fire}(inst)$ denotes normal non-control firing.

\end{definition}

\begin{definition}[System State]
A state is $S = \langle\mathcal{I}, \mathcal{F}, \Phi\rangle$, where:
\begin{itemize}[topsep=2pt,itemsep=1pt]
\item $\mathcal{I}: \text{Inst} \to \{\text{idle}, \text{ready}, \text{blocked}\}$ maps instruction status;
\item $\mathcal{F}: \text{Edge} \to \{0,\ldots,D\}$ maps destination FIFO/register occupancy;
\item $\Phi: \text{Edge} \to \mathbb{N}$ tracks cumulative token flow.
\end{itemize}

\end{definition}

\begin{definition}[Quiescent State]
State $S$ is \emph{quiescent} iff no instruction is ready: $\nexists i \in \text{Inst}: \mathcal{I}(i)=\text{ready}$.

\end{definition}

\begin{definition}[Deadlock]
A quiescent state $S$ is a \emph{deadlock} iff some token or loop state remains: $\exists e \in \text{Edge}: \mathcal{F}(e)>0$ or $\exists \phi$ in loop state.
\end{definition}

\begin{definition}[Runtime Mechanisms]
The runtime mechanisms are formalized as follows:

\begin{itemize}[topsep=2pt,itemsep=1pt]
\item \textbf{Priority Demotion (PD):} If instruction $i$ is blocked by full output, 
      $\text{priority}(i) \gets \min\{\text{priority}(j) : j \in \text{Inst}\}$
\item \textbf{Tag-Aware Admission (TAA):} Token $t$ is accepted by its consumers iff
\[
  \textit{accept(tag }t\textit{)} =
  \neg C_\text{full} \land
  \bigwedge_{v \in \text{Consumers}(t)} 
    \neg FIFO^{(v)}_\text{full}
\]
\end{itemize}

\end{definition}

\begin{lemma}[PD Firing]
\label{lem:pd}
Every firable instruction in a PD PE eventually fires.\hfill{\normalfont(trivial by round-robin arbitration)}
\end{lemma}
}

{\color{micro}We prove deadlock freedom for the derived ISA on the well-formed DFGs defined above. The BNF conditions support the loop-nesting induction. Within this scope, the proof covers ISA-expressible resource-sharing deadlocks.}

\subsection{Flow Conservation Invariants}

\begin{lemma}[Node Flow Balance]
\label{lem:flow}
At quiescence, for node $n$ with inputs $E_{in} = \{e_1,\ldots,e_k\}$ and outputs $E_{out} = \{e'_1,\ldots,e'_m\}$:
\begin{align}
\shortintertext{Arithmetic/Load:}
\Phi(e_i) - \mathcal{F}(e_i) &= \Phi(e_j) - \mathcal{F}(e_j) \quad \forall i,j \\
\Phi(e_i) - \mathcal{F}(e_i) &= \Phi(e'_k) \quad \forall i,k \\
\shortintertext{Steer/Steerrev/Store:}
\Phi(e_i) - \mathcal{F}(e_i) &= \Phi(e_j) - \mathcal{F}(e_j) \quad \forall i,j \\
\Phi(e_i) - \mathcal{F}(e_i) &\geq \Phi(e'_k) \quad \forall i,k
\end{align}
\end{lemma}

\begin{proof}
Consumed tokens = produced tokens + buffered tokens.
\end{proof}

\begin{lemma}[Philoop State Invariant]
\label{lem:phi}
At quiescence, for philoop $\phi$ with entry edge $e_0$, in-loop edges $e_{bi}, i\in\{0,1\}$, and output $e'_{k}$:
\begin{flalign}
\text{All states:} \; &\Phi(e_{bi}) - \mathcal{F}(e_{bi}) = \Phi(e_{bj}) - \mathcal{F}(e_{bj}) \; \forall i,j &&\\
\text{Initial state:} \; & \Phi(e_0) \leq \Phi(e'_{j}) + \mathcal{F}(e_0) &&\\
& \Phi(e_{bi}) - \mathcal{F}(e_{bi}) = \Phi(e'_{k}) \; \forall i,k &&\\
\text{Loop state:} \; & \Phi(e_{bi}) - \mathcal{F}(e_{bi}) + 1 = \Phi(e'_{k}) \; \forall i,k&&
\end{flalign}
\end{lemma}

\begin{proof}
Initial state processes $e_0$, loop state processes $e_b$.
\end{proof}

\subsection{Base Case: Acyclic Graphs}

\begin{lemma}[DAG Liveness]
\label{lem:dag}
A well-formed acyclic DFG mapped onto PD PEs with unblocked outputs cannot deadlock.\hfill{\normalfont(trivial)}
\end{lemma}


\subsection{Circle Analysis}

\begin{lemma}[Circle Drainage]
\label{lem:circle}
In a circle $C$ of an innermost loop $L$ at quiescence, at least one edge is empty.
\end{lemma}

\begin{proof}
Assume all edges in $C$ are non-empty. Let $\phi$ be the philoop in $C$ (well-formed DFG only allows backedge at philoop).
Define potential $\Psi(e) = \Phi(e)$ for edge $e$.

Traversing $C$ from $\phi$'s output: each non-empty edge $e$ decreases potential by $\mathcal{F}(e) \geq 1$.
After traversing $k$ non-empty edges back to $\phi$: $\Psi(\text{back}) \leq \Psi(\text{out}) - k$.

By Lemma~\ref{lem:phi}, $\phi$ fulfills: $\Psi(\text{out}) + \mathcal{F}(e)_{back} - \Psi(\text{back}) \leq 1$, where $\mathcal{F}(e)_{back}\geq0$.
But $k \geq 3$ (minimum circle: $\phi$ $\to$ result register $\to$ input channel $\to$ $\phi$), yielding $\Psi(\text{out}) - \Psi(\text{back}) \geq  3$ $\Rightarrow$ contradiction.
\end{proof}

\noindent\textbf{Claim 1:} At quiescence, each circle of an innermost loop $L$ either has $\phi$ in initial state with all edges empty or contains exactly one token with $\phi$ in loop state (A conclusion from Lemma~\ref{lem:phi} and Lemma~\ref{lem:circle}).


\subsection{Loop Abstraction}

\begin{lemma}[Loop Drainage under Balance]
\label{lem:loop}
An innermost loop $L$ with balanced entry flows and unblocked exits 
contains no tokens at quiescence.
\end{lemma}

\begin{proof}

\noindent\textbf{Step 1:} By contradiction, assume $\exists e^* \in L: \mathcal{F}(e^*) > 0$ at quiescence.

\noindent\textbf{Step 2:} Define trace function $T: \text{Node} \to \text{Node}$:
\begin{flalign}
T(n) =  \begin{cases}
\text{source}(e) & \text{if } \exists e \in \text{in}(n): \mathcal{F}(e) = 0 \\
\text{target}(e') & \text{if } \forall e \in \text{in}(n): \mathcal{F}(e) > 0, and \\ &\exists e' \in \text{out}(n): \mathcal{F}(e') = D
\end{cases}
\end{flalign}


\noindent\textbf{Step 3:} Starting from $n^* = \text{target}(e^*)$, apply $T$ iteratively.

\noindent\textbf{Claim 2:} The trace remains in $L$.
\begin{proof}
Case 1: Exit via $\sigma$ or $\phi$ in loop state - trivially impossible (unblocked assumption).

Case 2: Exit via $\phi$ in the initial state. If trace reaches initial-state $\phi_0$ and attempts to exit via its empty $e_0$:

By trace construction, we arrived at $\phi_0$ from inside $L$.
This means $\phi_0$ has processed fewer tokens than some $\phi_1$ that fed the original non-empty edge $e^*$.
Formally: $\Phi(e_{out})_{\phi_0} < \Phi(e_{out})_{\phi_1}$.
Balanced entry flows require: $\Phi(e_0)_{\phi_0} = \Phi(e_0)_{\phi_1}$, meaning all the $\phi$ will generate the same number of tokens ($M$ tokens) when it consumes the data in $e_0$ and returns to the initial state.
The empty $e_0$ and the initial state of $\phi_0$ mean $\phi_0$ has finished all the $M$ tokens, meaning that $\phi_1$ generates $\ge M+1$ tokens, leading to a contradiction.\qedhere


\end{proof}

\noindent\textbf{Step 4:} Since $|L| < \infty$, $\exists k > j: T^k(n^*) = T^j(n^*)$, forming cycle $\mathcal{C}$.

\noindent\textbf{Step 5:} Analyze $\mathcal{C}$:

- If $\mathcal{C}$ uses second case of $T$: potential strictly decreases around cycle $\Rightarrow$ contradiction

- If $\mathcal{C}$ uses only first case: all edges co-directional $\Rightarrow$ $\mathcal{C}$ is a circle with all empty edges

By Claim~1, the circle contains only the initial-state $\phi$.
By Claim~2, when coming across the initial-state $\phi$, the trace construction will apply the second case of $T$ $\Rightarrow$ contradiction. \qedhere

\end{proof}

\begin{lemma}[Equivalent Flow under Balance]
\label{lem:gen}
An innermost loop $L$ with balanced entry flows $K$ and unblocked exits has generated $K$ exit flows at quiescence.
\end{lemma}
\begin{proof}
A correct DFG controls both the {$pred$} of $\phi$ and the {$pred$} of $\sigma$ using the same signal, ensuring that data are produced only by $\sigma$ when the $\phi$ nodes return to initial state. 
And according to Lemma~\ref{lem:loop}, we have that all the control signals are consumed (no non-empty edge).
Thus, the consumption rate equals.
\end{proof}

\subsection{Hierarchical Composition}

\begin{theorem}[Loop Hierarchy Abstraction]
\label{thm:hierarchy}
Any innermost loop $L$ can be abstracted as hyper-node $H_L$ with flow equations:
\begin{gather}
    \begin{aligned}
        &\Phi_{\text{in}}(H_L,i) - \mathcal{F}(e_0)_i - \Phi_{\text{out}}(H_L,j) = V_{ij}, \\
        &\qquad\text{if } \exists \text{ path from } \phi_i \text{ to } \sigma_j
    \end{aligned} 
    \label{eq:hypernode1} \\
    \begin{aligned}
        &\Phi_{\text{in}}(H_L,i) - \mathcal{F}(e_0)_i - V_{ik} \\
        &\quad = \Phi_{\text{in}}(H_L,j) - \mathcal{F}(e_0)_j - V_{jk},
         \\
        &\qquad\text{if } \exists \text{ path}_1 \text{ from } \phi_i \text{ to } \sigma_k \\
        &\qquad\text{and } \exists \text{ path}_2 \text{ from } \phi_j \text{ to } \sigma_k
    \end{aligned}
    \label{eq:hypernode2}
\end{gather}
where $V_{ij} \in [0, D \cdot |L|]$ is bounded and is a virtual buffer.
\end{theorem}
\begin{proof}
We first define the hyper-node's state and establish its governing equations, then prove that this abstraction is a sound representation of the loop $L$.

\noindent\textbf{1. State Definition and Flow Equations.}
We define the internal state of $H_L$ using a set of virtual buffers, $V_{ij}$, representing the token differential between a reachable input-output pair $(\phi_i, \sigma_j)$:
\[V_{ij} = \begin{cases}
\Phi_{in}(H_L,i) - \mathcal{F}(e_0)_i - \Phi_{out}(H_L,j) & \text{if path exists} \\
0 & \text{otherwise}
\end{cases}\]
This definition immediately establishes the primary flow equation, Eq.~\eqref{eq:hypernode1}. By considering two input paths converging on a single output, the consistency requirement between their respective virtual buffers directly yields the second flow equation, Eq.~\eqref{eq:hypernode2}.

\noindent\textbf{2. Soundness of the Abstraction.}
The abstraction is sound because the loop $L$ is guaranteed to exhibit the essential properties required by the hyper-node model:

\begin{itemize}[topsep=2pt, itemsep=1pt, leftmargin=*]
    \item \textbf{Bounded State:} The total number of in-flight tokens within $L$ is constrained by its FIFO capacities, upper-bounded by $D \cdot |L|$. 

    \item \textbf{Flow Conservation and Progress:} The conservation laws governing the hyper-node's I/O are guaranteed to hold. Lemma~\ref{lem:gen} and Lemma~\ref{lem:flow} ensure that the token consumption and production ratios are strictly enforced as topological invariants. Furthermore, Lemma~\ref{lem:loop} guarantees liveness, ensuring that consumed inputs will always make progress and eventually contribute to outputs, respecting the causal order enforced by $\phi$ semantics. \qedhere
\end{itemize}
\end{proof}

\begin{theorem}[Single PE Deadlock Freedom]
\label{thm:single}
When no input channel is shared, a PE with priority demotion cannot deadlock.
\end{theorem}

\begin{proof}

\textbf{Structural induction on loop nesting depth $d$:}

\textbf{Base ($d=0$):} No loops $\Rightarrow$ acyclic $\Rightarrow$ Lemma~\ref{lem:dag}.

\textbf{Inductive step:} Assume theorem holds for depth $< d$.
For depth $d$:
\begin{enumerate*}[topsep=2pt,itemsep=1pt]
\item Assume a deadlock exists.

\item Apply Theorem~\ref{thm:hierarchy} to all the innermost loops $\to$ depth $d-1$.

\item By the assumption, reduced system is deadlock-free.

\item Original deadlock $\Rightarrow$ reduced deadlock (abstraction preserves deadlock since (a) any non-empty edge inside the innermost loop will be reflected on the virtual buffers; (b) if the original loop of depth $d$ contains no ready node, the reduced $d-1$ loop contains no ready node; (c) $\phi$ in loop state of depth $d$ implies unbalanced entries, which is captured by non-zero virtual buffers).

\item Contradiction.
\end{enumerate*}
Therefore, single PE is deadlock-free.
\end{proof}

The Theorem~\ref{thm:single} also reveals the inherent reason why a spatial architecture~\cite{gobieski2022riptide,kong2025raccoon} with a similar ISA as Ariadne has no deadlock.

\subsection{Shared Channel and PE Composition}



\begin{lemma}[TAA Correctness]
\label{lem:taa}
Tag-aware admission with PD prevents deadlock.
\end{lemma}

\begin{proof}
TAA ensures: $\forall$ token $t$ in channel, $\exists$ reserved slot in the operand FIFO.
$\Rightarrow$ Channels logically bypassed $\Rightarrow$ Reduces to unshared case (Theorem~\ref{thm:single}).
\end{proof}


\begin{lemma}[Pairwise Composition]
\label{lem:pair}
Two PEs with PD+TAA compose into deadlock-free virtual PE.
\end{lemma}

\begin{proof}
Let $\text{PE}_0 \oplus \text{PE}_1 = \widehat{\text{PE}}$ where:
\begin{itemize}[topsep=2pt,itemsep=1pt]
\item Instructions: $\mathcal{I}_0 \cup \mathcal{I}_1$
\item FIFOs: $\mathcal{F}_0 \cup \mathcal{F}_1 \cup \mathcal{F}_{\text{inter}}$
\item Scheduler: arbitrary interleaving (both issue $\leq 1$/cycle)
\item TAA bookkeeping spans interconnect
\end{itemize}
$\widehat{\text{PE}}$ satisfies premises of Lemma~\ref{lem:taa} $\Rightarrow$ deadlock-free.
\end{proof}

\begin{theorem}[Array Deadlock Freedom]
\label{thm:array}
An $M \times N$ array with PD+TAA is deadlock-free.
\end{theorem}

\begin{proof}
Apply Lemma~\ref{lem:pair} iteratively:
\begin{align}
\text{Row reduction:} \quad & \text{PE}_{i,1} \oplus \cdots \oplus \text{PE}_{i,N} = \widehat{\text{PE}}_i \\
\text{Column reduction:} \quad & \widehat{\text{PE}}_1 \oplus \cdots \oplus \widehat{\text{PE}}_M = \widehat{\text{PE}}_{\text{array}}
\end{align}
After $MN-1$ compositions, the system becomes a single virtual PE, therefore, deadlock-free.
\end{proof}

\section{Related Works}

\noindent\textbf{Control Enhanced Spatial RDAs:}
Fifer~\cite{nguyen_fifer_2021} supports spatial pipelines of different basic blocks and restricts their execution resources.
UE-CGRA~\cite{torng_ultraelastic_2021} accelerates singly nested irregular loops using a ratiochronous clocking scheme.
DRIPS~\cite{tan2022drips} rebalances the streaming application pipeline and alleviates bottlenecks through dynamic reconfiguration.
Riptide~\cite{gobieski2022riptide}, Pipestitch \cite{serafin2023pipestitch}, and Raccoon \cite{kong2025raccoon} implement control flows using a set of control primitives.
DR-CGRA~\cite{hadar2024dr} runs each iteration as a separate CGRA thread and maps loop-carried dependencies to inter-thread communication.
However, they are highly spatial architectures and seldom try to explore the resource sharing through time-multiplexing PE.

\noindent\textbf{Control Enhanced Spatial-Temporal RDAs:}
REVEL~\cite{weng_hybrid_2020} and CDSDC~\cite{zhu2025cdsdc} use a few triggered-instruction PEs to handle the outer loop, while the innermost loop is pipelined on a systolic array.
Marionette~\cite{deng2023towards} dynamically schedules the execution of basic block pipelines via PE reconfiguration.
Nexus~\cite{juneja2025nexus} provides an active-message architecture in which instructions are packed in a package and are sent to vacant PEs for execution, enhancing the overall PE utilization.
Although these architectures try to explore the efficiency in the temporal plane, they focus on the performance and efficiency optimization, leaving the deadlock avoidance unsolved.

\section{Conclusion}
This work presents the first temporal RDA with provable deadlock-free progress, constant tag complexity, and latency-hiding execution. By unifying runtime flow control and local tagging, it sustains high utilization across irregular workloads and scales composably across tiles.

\section*{Acknowledgment}

This work is supported in part by the National Natural Science Foundation of China (Grant No.~62574118).

\bibliographystyle{IEEEtran}
\bibliography{sample-base}

\clearpage
%
%


\def\UrlBreaks{\do\/\do-\do_\do.}

\newcommand{\artifacturl}{%
  \href{https://github.com/SoftwareDefinedChipTHU/Ariadne-artifact}%
       {GitHub repository}}
\newcommand{\artifactdoi}{%
  \href{https://doi.org/10.5281/zenodo.21544216}%
       {10.5281/zenodo.21544216}}
\newcommand{\artifactlicense}{Apache License 2.0}


\appendix
\section{Artifact Appendix}

\subsection{Abstract}

This artifact provides the AriadneAE simulator, benchmark configurations, and
Windows/Ubuntu workflows for nine workloads.   A separate FPGA
package is included for supplementary inspection.

\subsection{Artifact check-list (meta-information)}

{\small
\begin{itemize}
  \item {\bf Algorithm:} Temporal cycle-driven CGRA simulation and functional
    output checking.
  \item {\bf Program:} Scala source code for the temporal CGRA simulator and
    the streaming log parser.
  \item {\bf Compilation:} SBT 1.9.9 with Scala 2.13.12.
  \item {\bf Data set:} Pre-generated temporal CGRA configurations for nine
    benchmarks.
  \item {\bf Run-time environment:} Java 11 and SBT 1.x on either Windows
    with CMD or Ubuntu/Linux with Bash.
  \item {\bf Hardware:} A conventional 64-bit CPU with 16\,GB of RAM.  No GPU,
    FPGA, or special accelerator is required.
  \item {\bf Run-time state:} No persistent service or database is required.
    The first SBT invocation downloads and caches dependencies.
  \item {\bf Execution:} A Windows batch file or an Ubuntu Bash script;
    individual workloads can also be selected from the command line.
  \item {\bf Metrics:} Simulation completion cycle and functional agreement
    with the software reference result.
  \item {\bf Output:} A verbose \path{output.log} trace and a concise parser
    summary containing completion and mismatch lines.
  \item {\bf Experiments:} Nine end-to-end temporal CGRA simulations.
  \item {\bf How much disk space required (approximately)?:} The simulator source and
    benchmark package is below 10\,MB.  At least 8\,GB of free space is
    recommended for dependencies, build products, and verbose logs.
  \item {\bf How much time is needed to prepare workflow (approximately)?:}
    10--30 minutes, primarily for the initial dependency download and
    compilation.
  \item {\bf How much time is needed to complete experiments
    (approximately)?:} Approximately 10--60 minutes for all nine workloads.
  \item {\bf Publicly available?:} \artifacturl
\item {\bf Code licenses (if publicly available)?:} \artifactlicense
\item {\bf Data licenses (if publicly available)?:} \artifactlicense

  \item {\bf Workflow automation framework used?:} Native Windows batch and
Ubuntu Bash scripts; no external workflow framework is required.
  \item {\bf Archived (provide DOI)?:} \artifactdoi
\end{itemize}
}

\subsection{Description}

\subsubsection{How to access}

The actively maintained repository is available at:

\begin{center}
https://github.com/SoftwareDefinedChipTHU/Ariadne-artifact
\end{center}

The permanent archived version is identified by:

\begin{center}
https://doi.org/10.5281/zenodo.21544216
\end{center}

Download and extract \path{Ariadne-artifact-simulator.zip} from the Zenodo
archive while preserving its directory structure.  The separate
\path{Ariadne-artifact-fpga.zip} package contains the Vivado/Vitis project
and is only briefly described in this appendix.
We recommend using the GitHub repository, which may include further updates
and optimizations.

The commands below assume that the current directory is the root of the
extracted \path{Ariadne-artifact-simulator.zip} package.  

\subsubsection{Hardware dependencies}

The primary evaluation is CPU-only and does not require an FPGA or GPU.
A 64-bit workstation with 16\,GB of RAM and 8\,GB of free disk space is
recommended.  Set the SBT/JVM heap to \texttt{-mem 12384}.  Fast local storage
is helpful because the simulator can produce large traces.

\subsubsection{Software dependencies}

\begin{itemize}
  \item Java Development Kit 11 or a compatible Java 11 runtime;
  \item SBT 1.x (the artifact pins SBT 1.9.9);
  \item Scala 2.13.12, downloaded automatically by SBT;
  \item Internet access for the first build, unless all SBT dependencies are
    already cached;
  \item CMD for \path{run_all_tests_windows.bat}, or Bash on Ubuntu/Linux for
    \path{run_all_tests_ubuntu.sh}.
\end{itemize}

The build downloads the Scala and Chisel dependencies declared in
\path{build.sbt}, together with the SBT Assembly plugin declared in
\path{project/plugins.sbt}.

\subsubsection{Data sets}

The \path{benchmark/} directory contains a pre-generated temporal CGRA
configuration for each workload:

\begin{verbatim}
ataxno  gemmno  k2mmno  k3mmno  fftno
mno     kmpno   nwno    spmvno
\end{verbatim}

For example, ATAX uses:

\begin{verbatim}
benchmark/ataxno.ll_t_arrays_output.txt
\end{verbatim}

The pre-generated \path{*_t_arrays_output.txt} files allow users to run
the Functional evaluation directly.

\subsection{Installation}

No system-wide installation is required beyond Java and SBT.
Open a terminal in the extracted artifact directory and run \texttt{sbt.bat}
on Windows or \texttt{sbt} on Ubuntu/Linux with the options
\texttt{-mem 12384 -batch -no-colors compile}.

A successful installation ends with an SBT \texttt{success} message.  The
first build can take several minutes while dependencies are downloaded.

\subsection{Experiment workflow}

\subsubsection{Complete Functional evaluation}

\paragraph{Windows}
Run the following command from CMD:

\begin{verbatim}
run_all_tests_windows.bat ^
  > ae-summary.log 2>&1
\end{verbatim}

\paragraph{Ubuntu/Linux}
Run the corresponding Bash workflow with:

\begin{verbatim}
chmod +x run_all_tests_ubuntu.sh
./run_all_tests_ubuntu.sh \
  > ae-summary.log 2>&1
\end{verbatim}

Both scripts execute the workloads in this order:

\begin{verbatim}
ataxno, gemmno, k2mmno, k3mmno, fftno,
mno, kmpno, nwno, spmvno
\end{verbatim}

For every workload, the script performs the following steps:

\begin{enumerate}
  \item runs \texttt{mycgratemporal.Main};
  \item redirects both standard output and standard error to
    \path{output.log};
  \item runs \texttt{OutParse.Main} on that log;
  \item records any nonzero process status; and
  \item continues to the next workload.
\end{enumerate}

The parser output and the script status messages are stored in
\path{ae-summary.log}.  Since \path{output.log} is overwritten for each
workload, it contains the full trace of the final SpMV workload when the
workflow finishes.

\subsubsection{Run a single workload}

Running a single workload is useful for a short Functional check or for
debugging.  For example, ATAX can be executed as follows.

\paragraph{Windows.}

\begin{verbatim}
sbt.bat -mem 12384 -batch -no-colors ^
  "runMain mycgratemporal.Main ataxno" ^
  > output.log 2>&1
sbt.bat -mem 12384 -batch -no-colors ^
  "runMain OutParse.Main output.log"
\end{verbatim}

\paragraph{Ubuntu/Linux.}

\begin{verbatim}
sbt -mem 12384 -batch -no-colors \
  "runMain mycgratemporal.Main ataxno" \
  > output.log 2>&1
sbt -mem 12384 -batch -no-colors \
  "runMain OutParse.Main output.log"
\end{verbatim}

The valid selectors and their entry functions are:

\begin{center}
\begin{tabular}{ll}
\hline
Selector & Function \\
\hline
\texttt{ataxno} & \texttt{ATAXTest} \\
\texttt{gemmno} & \texttt{gemmTest} \\
\texttt{k2mmno} & \texttt{K2MMTest} \\
\texttt{k3mmno} & \texttt{K3MMTest} \\
\texttt{fftno} & \texttt{FFTTest} \\
\texttt{mno} & \texttt{MERGESORTTest} \\
\texttt{kmpno} & \texttt{KmpTemporalTest} \\
\texttt{nwno} & \texttt{NWTemporalTest} \\
\texttt{spmvno} & \texttt{spmvTest} \\
\hline
\end{tabular}
\end{center}

\subsection{Evaluation and expected results}

The artifact meets the Functional criterion when:

\begin{enumerate}
  \item SBT compiles the project successfully;
  \item every selected simulator invocation reaches a line containing
    \texttt{Program finished};
  \item the parser successfully reads the log and reports its detected
    encoding; and
  \item the parsed summary contains no line with \texttt{differ}.
\end{enumerate}

A successful parser result has the following general form:

\begin{verbatim}
parse starts (UTF-8)
Program finished at cycle <cycle-number>
\end{verbatim}

On Windows, the detected encoding may instead be \texttt{UTF-16LE}.  If a
functional comparison fails, the summary contains a line such as:

\begin{verbatim}
Some values differ.
\end{verbatim}

The all-test scripts return exit code 0 when every simulator and parser process
completes successfully.  They return a nonzero exit code if any process fails.
Functional mismatches must additionally be checked through the absence of
\texttt{differ} lines in \path{ae-summary.log}.

\subsection{Notes}

\begin{itemize}
  \item The simulator is intentionally verbose.  A single
    \path{output.log} can grow to hundreds of megabytes or more.
  \item \texttt{readFile.scala} samples only the first 4\,KB for encoding
    detection and then parses the log through a 64\,KB buffered reader.  It
    does not load the entire log into one array or string.
  \item The parser accepts UTF-8, UTF-16LE, and UTF-16BE logs, with or without
    a byte-order mark.
  \item Do not run multiple copies of the all-test workflow in the same
    directory.  They would compete for \path{output.log} and may contend for
    the SBT server lock.
  \item The FPGA artifact is provided separately as
\path{Ariadne-artifa-ct-fpga.zip} requiring Vivado 2021.1, a VCU128 board, 32GB RAM, and $\sim$ 32GB disk.  Because full Vivado synthesis and
behavioral simulation can each take hours, the archive includes
a prebuilt bitstream and a recorded ATAX waveform for rapid inspection.
See the included \texttt{README.md} for the Vivado/Vitis configuration,
waveform inspection, and full reproduction instructions.

\end{itemize}






\end{document}